\documentclass[11pt]{article}

\usepackage[T1]{fontenc}
\usepackage{microtype}
\usepackage{amsmath,amsthm}
\usepackage{newpxtext,newpxmath}
\usepackage[margin=15pt,font=small,labelfont={bf}]{caption}
\usepackage[margin=1in]{geometry}
\usepackage[english]{babel}
\usepackage[utf8]{inputenc}
\usepackage[bottom,belowfloats]{footmisc}

\usepackage[backend=biber,style=alphabetic,maxalphanames=3,minalphanames=3,maxbibnames=99,minbibnames=99]{biblatex}
\usepackage{graphicx}
\usepackage{tabularray}
\usepackage{algorithm}
\usepackage[noend]{algpseudocode}

\AtBeginDocument{
  }
\usepackage{xcolor}
\usepackage[colorlinks=true,
    citecolor=darkgreen,
    linkcolor=darkred
]{hyperref}
\usepackage{aliascnt}
\definecolor{darkgreen}{rgb}{0,0.5,0.5}
\definecolor{darkred}{rgb}{0.5,0,0}
\newcommand\drop[1]{}
\newcommand*{\newaliastheorem}[3]{
  \newaliascnt{#1}{#2}
  \newtheorem{#1}[#1]{#3}
  \aliascntresetthe{#1}
  \expandafter\newcommand\csname #1autorefname\endcsname{#3}
}
\newtheorem{theorem}{Theorem}[section]
\newaliastheorem{proposition}{theorem}{Proposition}
\newaliastheorem{lemma}{theorem}{Lemma}
\newaliastheorem{corollary}{theorem}{Corollary}
\newaliastheorem{definition}{theorem}{Definition}
\newaliastheorem{conjecture}{theorem}{Conjecture}
\newaliastheorem{example}{theorem}{Example}
\newaliastheorem{remark}{theorem}{Remark}

\addto\extrasenglish{

}
\usepackage{tcolorbox}
\tcbuselibrary{breakable}
\newtcolorbox{algorithmbox}{
    breakable,
    colback=black!5,
    colframe=black!5,
    boxrule=0pt,
    sharp corners,
    left=3pt,
    right=12pt,
    top=5pt,
    bottom=5pt
}
\newtcolorbox{algorithmbox2}{
    breakable,
    colback=black!5,
    colframe=black!5,
    boxrule=0pt,
    sharp corners,
    left=7pt,
    right=7pt,
    top=5pt,
    bottom=5pt
}

\title{Coloring 3-Colorable Graphs Online}
\author{Ken-ichi Kawarabayashi\thanks{National Institute of Informatics \& The University of Tokyo, Tokyo, Japan, \texttt{k\_keniti@nii.ac.jp}.\\ 
    Supported by JSPS Kakenhi 22H05001, JP25K24465, and by JST ASPIRE JPMJAP2302.}
    \and 
    Hirotaka Yoneda\thanks{The University of Tokyo, Tokyo, Japan, \texttt{squar37@gmail.com}.\\ 
    Supported by JSPS JP25K24465, JST ASPIRE JPMJAP2302 and by JST ACT-X JPMJAX25CT.}
    \and 
    Masataka Yoneda\thanks{The University of Tokyo, Tokyo, Japan, \texttt{e869120@gmail.com}.\\ 
    Supported by JSPS JP25K24465 and JST ASPIRE JPMJAP2302.}}
\date{}
\begin{document}
\maketitle

\pagenumbering{gobble}

\begin{abstract}
    We study online graph coloring for 3-colorable graphs. For this problem, Kierstead (1998) presented a deterministic algorithm that uses $\widetilde{O}(n^{2/3})$ colors, and Vishwanathan (1992) presented a randomized algorithm that uses $\widetilde{O}(n^{1/2})$ colors in expectation. In this paper, we improve both algorithms. We achieve $O(n^{1/2+\varepsilon})$ colors for the deterministic case, and $O(n^{11/23+\varepsilon})$ colors in expectation for the randomized case, for any fixed $\varepsilon > 0$. Our algorithms do not necessarily run in polynomial time.
\end{abstract}

\newpage
{
    \setcounter{tocdepth}{2}
    \tableofcontents
    \clearpage
}
\pagenumbering{arabic}
\setcounter{page}{1}

\newpage

\section{Introduction}

\begin{figure}[!b]
    \centering
    \includegraphics[width=\linewidth]{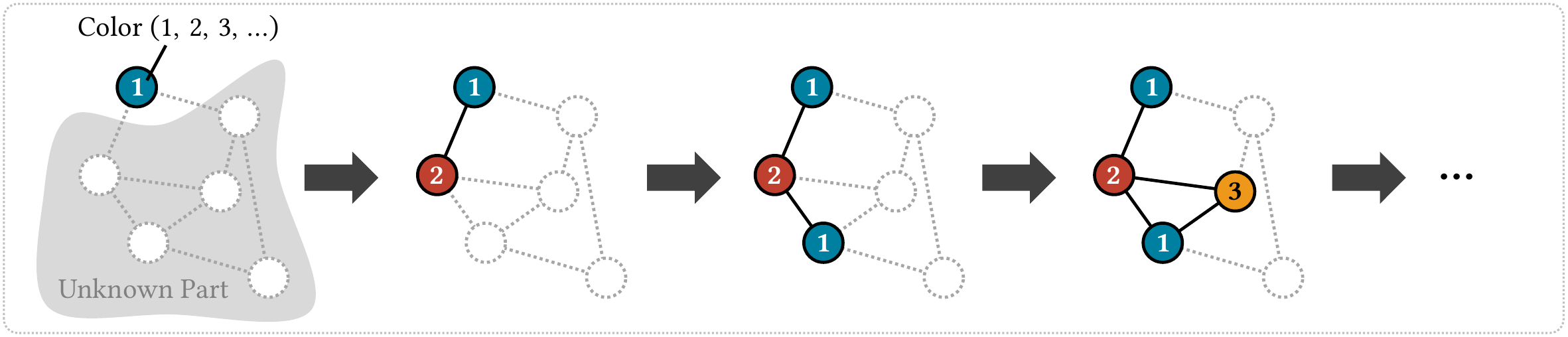}
    \caption{An example of online coloring.}
    \label{fig:1-intro}
\end{figure}

The \emph{graph coloring problem} is the problem of coloring the vertices of a graph $G = (V, E)$ with as few colors as possible, so that no two adjacent vertices share the same color. On the other hand, the \emph{online coloring problem} is the online version of graph coloring; the vertices are given one by one, and you must immediately and irrevocably color the received vertex before the next vertex arrives; see \autoref{fig:1-intro} for an example.

\begin{figure}[t]
    \centering
    \includegraphics[width=\linewidth]{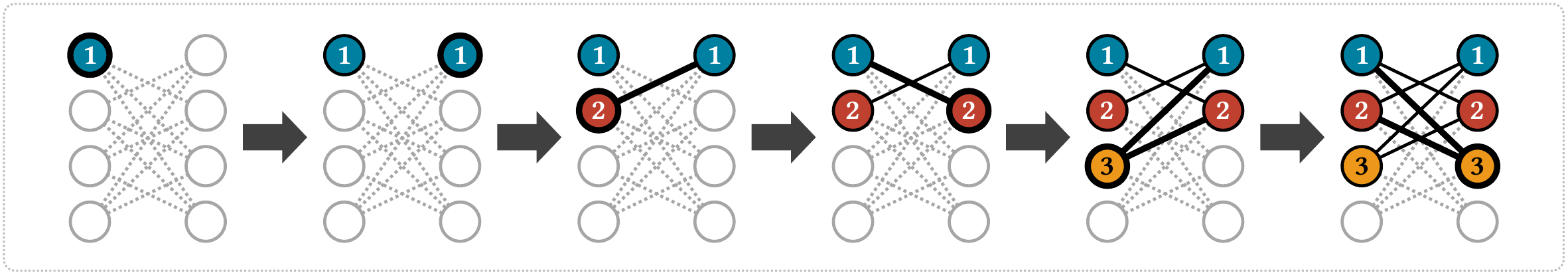}
    \caption{An example that First-Fit uses $n/2$ colors even for a bipartite graph.}
    \label{fig:1-firstfit-fail}
\end{figure}
\subsection{Historical Background}

Online coloring is a classical problem that many trivial algorithms fail. Arguably, the most intuitive algorithm is \emph{First-Fit}, which always uses the smallest available color. However, First-Fit sometimes requires $n/2$ colors even for a 2-colorable (bipartite) graph; see \autoref{fig:1-firstfit-fail}. Accordingly, online coloring has been widely studied since the 1980s.

\paragraph{Competitive ratio and limitations.} In online algorithms, one of the main research directions is competitive ratio\footnote{The competitive ratio of an algorithm is the worst possible value of ``the algorithm's performance'' (e.g., number of colors used) divided by ``the optimal performance'' (e.g., chromatic number).}, and this is also the case for online coloring.

For deterministic algorithms, Lov{\'a}sz, Saks, and Trotter gave the first non-trivial competitive ratio of $O(n / \log^* n)$ in 1989 \cite{LST89}. Then, it was improved to $O(n \log \log \log n / \log \log n)$ due to Kierstead in 1998 \cite{Kie98b} (although not explicitly stated), and it was further improved to $O(n / \log \log n)$ due to Kawarabayashi, Yoneda, and Yoneda in 2025 \cite[to appear in SODA '27]{KYY27}. In a recent preprint, a new bound of $O(n / (\log \log n)^{2-\varepsilon})$ is claimed \cite{KYY26}. For randomized algorithms, Vishwanathan gave the competitive ratio of $O(n / \log^{1/2} n)$ in 1992 \cite{Vis92}, and then Halld{\'o}rsson improved to $O(n / \log n)$ in 1997 \cite{Hal97}. In a recent preprint, an $O(n (\log \log n)^2 / \log^2 n)$-competitive algorithm is claimed \cite{KYY26}.

However, there are some impossibility results. Halld{\'o}rsson and Szegedy \cite{HS94} showed an $\Omega(n / \log^2 n)$ lower bound on the competitive ratio for both deterministic and randomized algorithms. In a recent preprint, an $\Omega(n / \log n)$ lower bound for the deterministic case is claimed \cite{KYY26}.

\paragraph{$k$-colorable graphs.} Given these strong negative results, online coloring for $k$-colorable graphs (for $k \geq 2$) received attention. For $k = 2$ (bipartite graphs), it is known that very few colors can be achieved; it is known that the optimal performance is between $[2 \log_2 n - 10, 2 \log_2 (n + 1)]$ colors \cite{GKM+14, LST89} for deterministic algorithms and between $[0.947 \log_2 n - O(1), 1.034 \log_2 n + O(1)]$ colors for randomized algorithms \cite{KYY27}. In both cases, the gaps are almost closed.

However, for $k \geq 3$, the problem becomes much more difficult. The best known results are $\widetilde{O}(n^{1-1/(k-1)})$ colors for randomized algorithms \cite{Vis92} and $\widetilde{O}(n^{1-2/(k(k-1))})$ colors for deterministic algorithms \cite{KYY27}. Even for $k = 3$, the best results are $\widetilde{O}(n^{1/2})$ and $\widetilde{O}(n^{2/3})$ colors \cite{Vis92, Kie98b}, and both results have been standing for more than 25 years. Note that \cite{KYY27} improved the deterministic performance for all cases except $k = 3$, but the $\widetilde{O}(n^{2/3})$-color result for $k = 3$ remained unbroken.

In addition, the best established lower bound for the case $k = 3$ is $\Omega(\log^2 n)$ colors, while several recent preprints \cite{Li26, Mag26, LL26} claim improved lower bounds.\footnote{For recent preprints, \cite{Li26} claims $e^{\Omega((\log n)^{1/3} (\log \log n)^{2/3})}$, \cite{Mag26} claims $\Omega(n^{1 / (\log^* n + 3)})$, and \cite{LL26} claims $\Omega(n^{18/89})$, all for both deterministic and randomized algorithms.} There is still a large gap between upper and lower bounds. Therefore, online coloring for $k$-colorable graphs $(k \geq 3)$ remains a significant open question.
\subsection{Related Work}

Many other studies are known on online graph coloring. First, for special graph classes, it is known that planar graphs \cite{Ira94} and bounded tree-width graphs \cite{AS21} can be colored within $O(\log n)$ colors, and graphs with large odd girths can be colored within $O(n^\varepsilon)$ colors \cite{YY26}. Interval graphs can also be colored efficiently; a lower and upper bound of competitive ratio $3$ is known \cite{KT81}. Furthermore, $d$-degenerate graphs can be colored within $O(d \log n)$ colors, even with First-Fit \cite{Ira94}. See \cite{Kie98a} for more of a survey.

Second, the \emph{random-order} setting, where the graph $G = (V, E)$ is fixed and the vertices arrive in random order, is also widely studied. \cite{YY27} shows that for every fixed $k$, there exists an exponential-time randomized algorithm which colors any $k$-colorable graph within $O(k^3 \log^2 k \log^4 n)$ colors, in the random-order model. This achieves $O(\log^4 n)$ colors for $k = 3$, significantly better than the $\widetilde{O}(n^{1/2})$-color best result for arbitrary-order model \cite{Vis92}. In addition, \cite{LL27} proved that First-Fit performs poorly for bipartite graphs even in the random-order model, using $\Omega(n^{1/2000})$ colors.

Third, as a related topic, \emph{online edge coloring} is also studied, where we color edges (instead of vertices) which arrive one by one, so that no two adjacent edges share the same color. Edge coloring is significantly easier than ordinary vertex coloring; a $(1 + o(1))$-competitive algorithm is known for graphs with maximum degree $\Delta = \omega(\log n)$ \cite{BSV+24, BSV+25}.
\subsection{Our Contributions}

In this paper, we present new algorithms for online coloring 3-colorable graphs (the $k=3$ case).

\begin{theorem}\label{thm:1-main-1}
    For every fixed $\varepsilon > 0$, there exists a deterministic online coloring algorithm for 3-colorable graphs that uses $O(n^{1/2+\varepsilon})$ colors.
\end{theorem}

\begin{theorem}\label{thm:1-main-2}
    For every fixed $\varepsilon > 0$, there exists a randomized online coloring algorithm for 3-colorable graphs that uses $O(n^{11/23+\varepsilon})$ colors in expectation.
\end{theorem}

These results break the long-standing barriers since the 20th century. For the deterministic case, our result (\autoref{thm:1-main-1}) improves on the $\widetilde{O}(n^{2/3})$-color result of 1998 \cite{Kie98b}. For the randomized case, our result (\autoref{thm:1-main-2}) improves on the $\widetilde{O}(n^{1/2})$-color result of 1992 \cite{Vis92}.

We note that both of our algorithms do \textbf{not} run in polynomial time. Therefore, our results are alternatives rather than strictly superior to previous results \cite{Kie98b, Vis92, KYY27}, which all run in polynomial time.

\paragraph{Independent and concurrent work.} A very recent preprint \cite{LL26}, published on November 29th, 2026, claimed the same $O(n^{1/2+\varepsilon})$ bound for deterministic 3-colorable case. However, the preprint was not written in a comprehensible way, and therefore we were not able to verify the result. We believe that our paper is easier to understand. In addition, we independently obtained the result (\autoref{thm:1-main-1}) on November 22nd, 2026, which is earlier than the publication date of the preprint \cite{LL26}. See ``Relation to Recent Preprint'' right after \autoref{sec:5} for details.
\subsection{The Importance of 3-Colorable Graphs}

In the field of online coloring, developing algorithms for 3-colorable graphs (the case $k = 3$) is considered particularly important for the following reasons.

\begin{description}
    \item[\textbf{The smallest difficult case.}] For online coloring of $k$-colorable graphs, the case $k = 2$ (bipartite graphs) is considered easy, as these graphs can be colored online with $O(\log n)$ colors. The case $k = 3$ is the smallest case where the limits on online coloring are far from being established.
    \item[\textbf{The domino effect.}] The improvement on the 3-colorable case typically yields better algorithms for $k$-colorable graphs for all subsequent $k \geq 4$. For example, if there is a randomized online coloring algorithm for $k$-colorable graphs that uses $O(n^{1-1/\alpha})$ colors, there is a randomized online coloring algorithm for $(k+1)$-colorable graphs that uses $O(n^{1-1/(\alpha+1)})$ colors \cite{Vis92}. For our results, the improvements for $k \geq 4$ are shown in \autoref{tab:1-intro}, obtained via \cite[Lemma 3.16]{KYY27} for deterministic algorithms and \cite{Vis92} for randomized algorithms.
\end{description}

The 3-colorable case is considered important also for graph coloring in general. This is because determining ``whether a graph is $k$-colorable or not’’ can be done in polynomial time when $k = 2$, but is NP-complete when $k \geq 3$. Thus, the question of coloring 3-colorable graphs with few colors in polynomial time has been extensively studied, starting from \cite{Wig82}. The best-known algorithm uses $O(n^{0.1954})$ colors \cite{KTY24, BHL27}, and a recent preprint claims an algorithm that uses $O(n^{0.1537})$ colors \cite{DKY+26}. This question also has a ``domino effect'' in some sense, where an improvement on the 3-colorable case yields improvements on the $k$-colorable case for all $k \geq 4$ \cite{Wig82}.

\begin{table}[t]
    \centering

\begingroup%
\small%
\definecolor{ColoringHighlight}{RGB}{204,230,230}%
\def\CBbound#1{\widetilde{O}(n^{#1})}%
\ifdefined\ColoringBoundsBox\else%
  \newsavebox{\ColoringBoundsBox}%
\fi%
\def\CBTable#1{%
\begin{tblr}{
  width = 90em,
  colspec = { Q[c,m] Q[l,m] *{4}{Q[c,m]} },
  colsep = #1, rowsep = 3.6pt,
  rows = {font=\small},
  hline{1,5,7} = {0.8pt},
  hline{2} = {0.6pt},
  cell{4,6}{2-6} = {bg=ColoringHighlight},
}
  \SetCell[c=2]{c} Chromatic Number $k$ &
    & $3$ & $4$ & $5$ & $6$ \\
  \SetCell[r=3]{c} Deterministic
    & Previous Result
    & $\CBbound{1-1/3}$ & $\CBbound{1-1/6}$
    & $\CBbound{1-1/10}$ & $\CBbound{1-1/15}$ \\
    & with $\CBbound{14/17}$ for $k{=}4$ \cite[Section 4]{KYY27}
    & --- & $\CBbound{1-1/5.67}$ & $\CBbound{1-1/9.67}$ & $\CBbound{1-1/14.67}$ \\
    & Our Result
    & $\CBbound{1-1/2+\varepsilon}$ & $\CBbound{1-1/5+\varepsilon}$
    & $\CBbound{1-1/9+\varepsilon}$ & $\CBbound{1-1/14+\varepsilon}$ \\
  \SetCell[r=2]{c} Randomized
    & Previous Result
    & $\CBbound{1-1/2}$ & $\CBbound{1-1/3}$
    & $\CBbound{1-1/4}$ & $\CBbound{1-1/5}$ \\
    & Our Result
    & $\CBbound{1-1/1.92}$ & $\CBbound{1-1/2.92}$
    & $\CBbound{1-1/3.92}$ & $\CBbound{1-1/4.92}$ \\
\end{tblr}%
}%
\sbox{\ColoringBoundsBox}{\CBTable{2pt}}%
\ifdim\wd\ColoringBoundsBox>\linewidth
  \resizebox{\linewidth}{\height}{\usebox{\ColoringBoundsBox}}%
\else
  \edef\CBPadding{\the\dimexpr 2pt+(\linewidth-\wd\ColoringBoundsBox)/12-0.01pt\relax}%
  \CBTable{\CBPadding}%
\fi
\endgroup%
    \caption{The improvements in online coloring for $k$-colorable graphs for $k \geq 3$.}
    \label{tab:1-intro}
\end{table}
\subsection{Organization}

\autoref{sec:1.5} presents technical overviews of each algorithm. \autoref{sec:2} presents basic definitions and notations required for the main proof. \autoref{sec:3} presents our deterministic algorithm that achieves $\widetilde{O}(n^{1/2+\varepsilon})$ colors, which improves on Kierstead's result. \autoref{sec:4} presents our randomized algorithm that achieves $\widetilde{O}(n^{11/23+\varepsilon})$ colors, which cracks the long-standing square-root barrier. Finally, in \autoref{sec:5}, we conclude the paper by proposing some conjectures.
\section{Technical Overview}\label{sec:1.5}

In online coloring for 3-colorable graphs, the first step is to color vertices with First-Fit. Specifically, for a fixed parameter $d \geq 1$, and for each arriving vertex $v \in V$, if $v$ can be colored with one of colors $1, \dots, d$, then we color it with the smallest available color. Otherwise, $v$ must have neighbors with each color in $1, \dots, d$. Therefore, $|N_S(v)| \geq d$ holds for each $v \in T$, where $S$ is the set of vertices colored by First-Fit and $T = V \setminus S$ (see \autoref{fig:1-deterministic} (a)). Note that the parameter $d$ depends on how many colors we want to achieve (if we aim for $O(n^\alpha)$ colors, we set $d = \lceil n^{\alpha} \rceil$). The remaining question is how to color vertices in $T$ effectively, by utilizing the large-degree condition.

\subsection{Deterministic Online Coloring (\autoref{sec:3})}

\paragraph{Observing the ``flexibility'' of 3-coloring.}

The previous algorithms such as \cite{Kie98b, KYY27} utilized some structures of 3-colorable graphs to color vertices in $T$ effectively. Instead, we take a different strategy: we look at \emph{how many 3-colorings are possible} in the graph.

\begin{figure}[t]
\centering
\includegraphics[width=\linewidth]{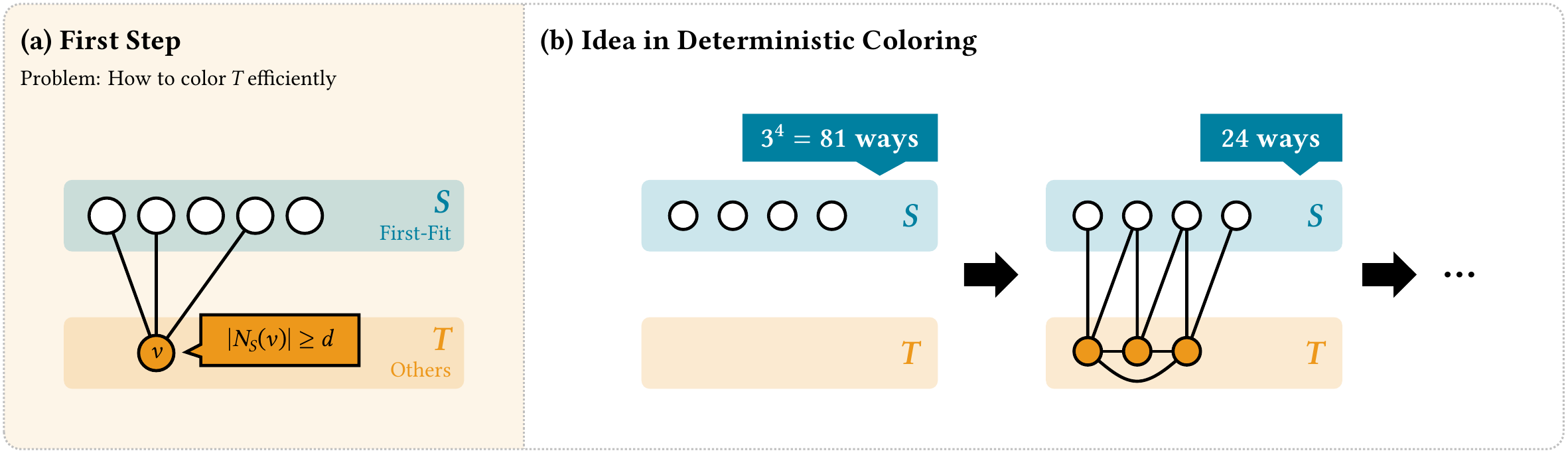}
\caption{(a) If First-Fit cannot color $v$, then $v$ has at least $d$ neighbors in $S$. (b) The core idea of deterministic online coloring: reducing the number of possible 3-colorings in $S$.}
\label{fig:1-deterministic}
\end{figure}

For simplicity, assume that all vertices in $S$ arrive earlier than $T$. Initially, there are up to $3^{|S|}$ ways to color $S$ when 3-coloring $G$, and as vertices and edges are added, the number of ways decreases (see \autoref{fig:1-deterministic} (b)). More precisely, we define a potential function for the set of ways to 3-color $S$, called \emph{flexibility} (\autoref{def:3-flex}), to develop the argument. The strategy is to show that when a small odd cycle appears in a graph, the flexibility decreases by a certain amount.

\paragraph{Using odd cycles.}

We briefly describe how to achieve $O(n^{1/2+\varepsilon})$ colors. Here, we need to color the vertices in $T$ with $O(n^{1/2+\varepsilon})$ colors with  $d = \lceil n^{1/2} \rceil$ (i.e., $|N_S(t)| \geq n^{1/2}$ for all $t \in T$). To color vertices in $T$, we use Yoneda and Yoneda's algorithm \cite{YY26} that colors any graph without (short) odd cycles of length at most $\ell_{\mathrm{max}}$ online with $O(n^{\varepsilon/2})$ colors, for a sufficiently large constant $\ell_{\mathrm{max}}$. When a short odd cycle
\begin{equation*}
    q_1 \to \dots \to q_\ell \to q_1 \quad (\ell \leq \ell_{\mathrm{max}})
\end{equation*}
\noindent
appears in $T$, then for every 3-coloring of $G$, every color $c \in \{1, 2, 3\}$ is used in at least one of $q_1, \dots, q_\ell$ because odd cycles are not bipartite. This means that at least one of $N_S(q_1), \dots, N_S(q_\ell)$ does not have color $c$ at all. With this restriction, we might hope for a decrease in flexibility. For example, in \autoref{fig:1-deterministic} (b), the 3-cycle reduces the number of ways to color $S$ from 81 to 24 (e.g., it is impossible that all four vertices have the same color $c$ in a 3-coloring of $G$).

However, this is not always the case. For example, if we already know that in every 3-coloring of $G$, all vertices in $N_S(q_1)$ have color 1 and all vertices in $N_S(q_2), \dots, N_S(q_\ell)$ have color 2. Then, even with the odd cycle, the number of ways to 3-color $S$ does not decrease at all.

\paragraph{Multiple bins.}

To address this issue, we prepare a few $(n^{o(1)})$ bins and color the vertices separately for each bin (using the short odd-cycle algorithm \cite{YY26}). An important observation is that, in the previous failed example, if we prepare two or more bins and if we put $q_1$ into a bin different from those of $q_2, \dots, q_\ell$, the issue is avoided. More generally, it can be shown (\autoref{lem:3-flex-mult}) that by carefully assigning each incoming vertex $v \in T$ to a bin, we can guarantee the following: whenever a short odd cycle appears within a bin, the flexibility decreases by a certain amount.

After an odd cycle is found for at least one bin, we \emph{reset} all bins and color the future vertices using completely new colors. In \autoref{lem:3-s-t-problem}, we show that the ``resets'' occur only $n^{1/2+o(1)}$ times (the proof uses the fact that flexibility decreases by a certain amount at each reset). Since we only use $n^{\varepsilon/2+o(1)}$ colors for one round, we can color the entire $T$ with $n^{1/2+\varepsilon/2+o(1)}$ colors.
\subsection{Randomized Online Coloring (\autoref{sec:4})}

\begin{figure}[!b]
\centering
\includegraphics[width=1.00\linewidth]{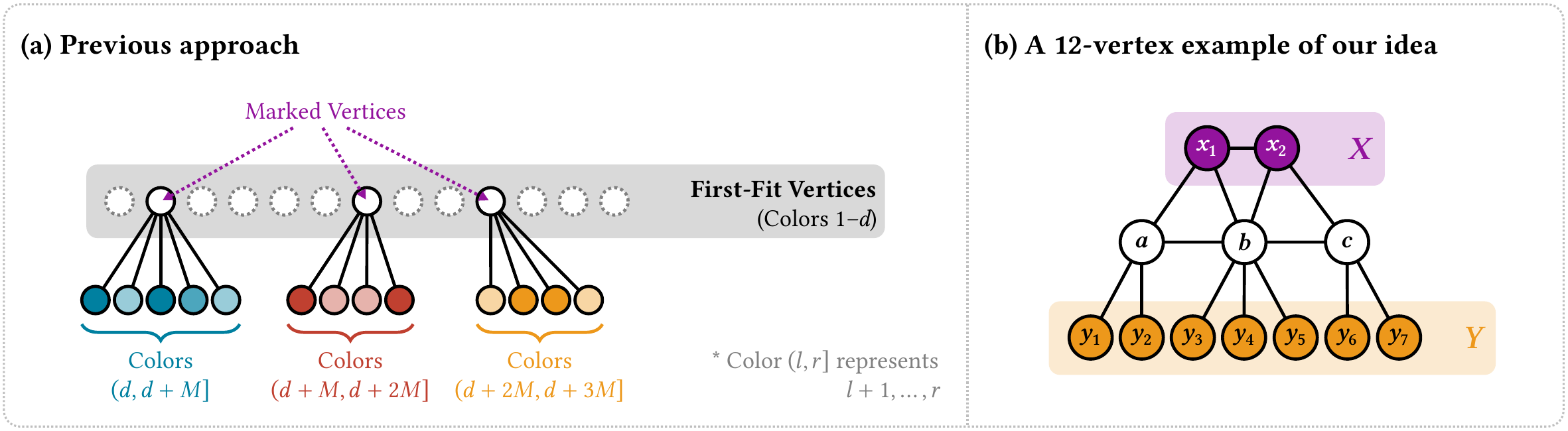}
\caption{(a) An illustration of the previous randomized approach by Vishwanathan \cite{Vis92}. (b) A twelve-vertex example that if we know the colors of $X = \{x_1, x_2\}$, there are at most two possibilities of colors for each vertex in $Y$ in a proper 3-coloring.}
\label{fig:1-randomized}
\end{figure}

\paragraph{Previous approach.}

For randomized algorithms for online coloring 3-colorable graphs, Vishwanathan \cite{Vis92} achieved $\widetilde{O}(n^{1/2})$ colors. First, we explain how to achieve this bound. The idea is that for each $s \in S$, the neighboring vertices $N_T(s)$ form a bipartite subgraph. Here, bipartite graphs can be colored online with $M = O(\log n)$ colors \cite{LST89}. Technically, we use the following algorithm to color vertices in $T$.

\begin{algorithmbox}
\begin{enumerate}
\item First, for each arrival of vertex $s \in S$, mark this vertex with probability $(3 \ln n) / d$, independently at random.
\item For each arriving vertex $t \in T$, there exists a marked vertex $s$ in $N_S(t)$ with high probability (at least probability $1-1/n^3$), due to $|N_S(t)| \geq d$. We color $t$ using the bipartite-graph procedure that is used for coloring vertices in $N_T(s)$, as shown in \autoref{fig:1-randomized} (a).
\end{enumerate}
\end{algorithmbox}

\paragraph{Limitations.}

There is a trade-off relationship in this approach. We use $d$ colors for First-Fit (to color vertices in $S$) and expected $\{n \cdot (3 \ln n) / d\} \cdot M = \widetilde{O}(n/d)$ colors for bipartite-graph procedure (to color vertices in $T$). Therefore, we use $d + \widetilde{O}(n/d)$ colors in expectation. With $d = n^{1/2}$, we obtain an algorithm that achieves $\widetilde{O}(n^{1/2})$ colors. This explains why the previous approach, which relies on direct neighbors (i.e., distance-1 neighbors), is not enough to break the square-root barrier.

\paragraph{New idea.}

To break the square-root barrier, we use distance-2 and further neighbors. As an example, consider the twelve-vertex graph in \autoref{fig:1-randomized} (b). This graph has a special property about its 3-coloring: if we know the color assignment (i.e., red/green/blue) of vertices in $X$, then there are always at most two possibilities of colors for each vertex in $Y$. For example, in this graph, if we know that $x_1$ has red and $x_2$ has blue, then we know that $y_4$ has either red or blue (because $b$ must have green) and $y_1, y_2$ have either red or green.

As we will discuss in \autoref{sec:4.2}, graphs satisfying this property are easy to color, even without knowing the actual colors of $X$ in 3-colorings. Indeed, a randomized algorithm in \autoref{lem:4-ban-lemma} requires only $O(|X| \log n)$ colors in expectation to color all vertices in $Y$. Note that vertices in $Y$ do not need to be direct neighbors of $X$; indeed, in the example shown in \autoref{fig:1-randomized} (b), each vertex in $Y$ is a distance-2 neighbor of $X$. Therefore, $|Y|$ can be much larger than what we can guarantee by looking at distance-1 neighbors, that is, $|Y| \gg d|X|$.

\paragraph{Goals and obstacles.}

Our goal is to apply this approach with $\mathbb{E}[|X|] = \widetilde{O}(n^{11/23})$ even when $|Y| = \Theta(n)$. However, the biggest challenge is how to construct such a structure online. In particular, in \autoref{fig:1-randomized} (b), there are many triangles $C_3$, but difficult instances of online coloring do not necessarily contain $C_3$. To this end, we develop an algorithm that forces a structure in which several five-cycles $C_5$ are entangled in a complex manner. See the details in \autoref{sec:4.4}.

\section{Preliminaries}\label{sec:2}

\subsection{Notation}\label{sec:2.1}

\paragraph{Basic notation.}

In the $O, \Omega, \Theta$-notation, we use $\widetilde{O}(f(n)), \widetilde{\Omega}(f(n))$, and $\widetilde{\Theta}(f(n))$ to hide polylogarithmic factors in $n$. For a positive integer $n$, we denote $[n] = \{1, \dots, n\}$. We generally assume base 2 for the logarithm.

\paragraph{Graphs.}

Let $G = (V, E)$ be a simple undirected graph. The set of vertices adjacent to a vertex $v \in V$ is denoted by $N(v)$. The set of vertices adjacent to at least one vertex in $S \subseteq V$ is denoted as $N(S)$, that is, $N(S) = \bigcup_{v \in S} N(v)$. For $X \subseteq V$, we also denote $N_X(v) = N(v) \cap X$ and $N_X(S) = N(S) \cap X$. The subgraph of $G$ induced by $S \subseteq V$ is denoted as $G[S]$.

We denote a $k$-coloring of $G$ by a mapping $\varphi: V \to [k]$, where $\varphi(v)$ is the color of vertex $v \in V$ and $\varphi(u) \neq \varphi(v)$ for each $\{u, v\} \in E$. Its chromatic number is denoted by $\chi(G)$.
\subsection{Definitions and Basic Facts}\label{sec:2.2}

\begin{definition}\label{def:2-online-coloring}
    In the online coloring problem, an undirected graph $G = (V, E)$ starts empty; i.e., it has no vertices. The vertices of $G$ are given one by one. Immediately after a vertex $v$ arrives (along with all edges incident to previously arrived vertices), we must assign a color $c(v) \in \mathbb{N}$ that differs from the colors of all adjacent vertices. The goal is to minimize the number of colors used, $|\{c(v) : v \in V\}|$.
\end{definition}

The final number of vertices $n$ is not known in advance in the definition above. However, it is standard to assume that $n$ is known in advance. This is justified by the following lemma.

\begin{lemma} \label{lem:2-n-is-unknown}
    Let $f: \mathbb{N} \to \mathbb{R}_{\geq 0}$ be a non-decreasing unbounded function.
    \begin{enumerate}
        \item[(a)] For a specific monotone graph class (e.g., $k$-colorable graphs), suppose that there exists a deterministic online coloring algorithm for $n$-vertex graphs that uses at most $f(n)$ colors, for every $n \in \mathbb{N}$. Then, there exists a deterministic online coloring algorithm for this graph class that uses at most $4f(n)$ colors, even when the final number of vertices $n$ is not known in advance.
        \item[(b)] The same claim also applies for randomized algorithms against an oblivious adversary, with the color bounds in both the assumption and the conclusion interpreted in expectation.
    \end{enumerate}
\end{lemma}

\begin{proof}
    The deterministic case (a) was already proved in \cite[Lemma 3.1]{KYY27}, but for completeness, we prove it here. Consider the following algorithm when $n$ is unknown:
    \begin{algorithmbox2}
        For $i = 0, 1, 2, \dots$, perform the following steps:
        \begin{itemize}
            \item Let $t_i$ be the largest integer such that $f(t_i) \leq 2^i$ (or $t_i = 0$ if no such integer exists). For the next $t_i$ vertices (or until all vertices arrive), we use an algorithm for $t_i$-vertex graphs, using completely new colors.\footnotemark
        \end{itemize}
    \end{algorithmbox2}
    \footnotetext{For example, if $f(n) = \sqrt{n}$, we use an algorithm for $1$-vertex graphs for the first $1$ vertex, then an algorithm for $4$-vertex graphs for the next $4$ vertices, then an algorithm for $16$-vertex graphs for the next $16$ vertices, and so on.}
    \noindent
    Let $i' := \lceil \log_2 f(n) \rceil$. Since $f(n) \leq 2^{i'}$, we have $t_{i'} \geq n$, so the process with $i > i'$ never occurs. Thus, we used at most $f(t_0) + \dots + f(t_{i'}) \leq 2^0 + \dots + 2^{i'} < 2^{i'+1} = 2^{\lceil \log_2 f(n) \rceil + 1} \leq 4f(n)$ colors. The randomized case (b) can be proved as well in a similar manner.
\end{proof}
\begin{figure}[!b]
\centering
\includegraphics[width=\linewidth]{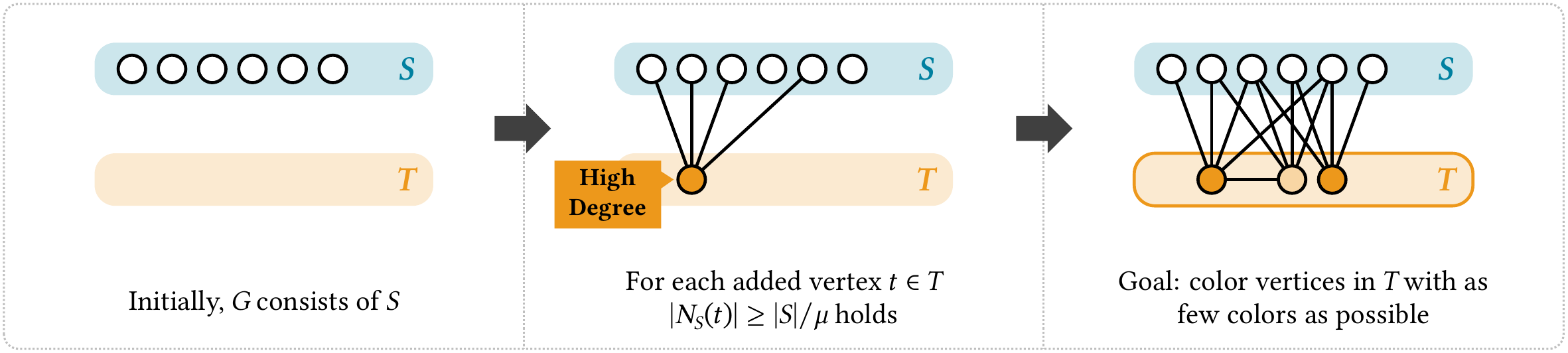}
\caption{An illustration of the S-T problem. The vertex set $S$, uncolored, is given first, and each new vertex $t \in T$ satisfies $|N_S(t)| \geq |S|/\mu$.}
\label{fig:s-t-problem}
\end{figure}

\subsection{Alternative View: S-T Problem}\label{sec:2.3}

A building block of many online coloring algorithms, including those for 3-colorable graphs \cite{Vis92, Kie98b, KYY27}, is the First-Fit strategy. To explain this, let $d \geq 1$ be a fixed parameter. When a new vertex $v \in V$ arrives, if $v$ can be colored with some of the colors $1, \dots, d$, then we color $v$ with the smallest available color (First-Fit). Otherwise, $v$ must have neighbors of each color $1, \dots, d$. Hence, $|N_S(v)| \geq d$ holds for each $v \in T$, where $S$ is the set of vertices colored by First-Fit and $T$ is the rest of the vertices. The plan is to color the vertices in $T$ by exploiting the large-degree condition.

\paragraph{S-T Problem.} Importantly, the procedure of coloring vertices in $T$ can be reduced to the following \emph{S-T problem}, first defined in \cite{KYY27}, which considers the case where $S$ is given in advance before the vertices in $T$ arrive (and no edges inside $S$). This reduction makes the algorithm easier to understand because it avoids temporal ambiguity between past and future vertices.

\begin{definition}
In the S-T problem, we initially specify a vertex set $S \ (\neq \emptyset)$ and the density parameter $\mu \geq 1$. Initially, the graph $G = (V, E)$ consists of the vertex set $S$ and no edges. Vertices are added to $G$ one by one, together with their incident edges. We denote the current set of added vertices by $T := V \setminus S$. Each added vertex $t \in T$ satisfies $|N_S(t)| \geq |S|/\mu$. Immediately after a vertex $t \in T$ (and its incident edges) is added, we must assign its color $c(t) \in \mathbb{N}$. This color must differ from the colors of all its neighbors in $T$. Note that in the S-T problem, the vertices in $S$ will not be colored. See \autoref{fig:s-t-problem} for the illustration.
\end{definition}

\begin{lemma} \label{lem:s-t-problem}
Let $n \in \mathbb{N}$. For a specific monotone graph class $\mathcal{X}$ that is closed under addition of isolated vertices (e.g., $k$-colorable graphs), suppose there exists a deterministic algorithm for the S-T problem with parameter $\mu$ where $|S| = n, |T| \leq n$ (that is, $|N_S(t)| \geq n/\mu$ for all $t \in T$) that uses $x$ colors. Then, there exists a deterministic online coloring algorithm for $n$-vertex graphs of class $\mathcal{X}$ that uses at most $x + \lceil n/\mu \rceil$ colors. The same claim also applies for randomized algorithms against an oblivious adversary, with the color bounds in both the assumption and the conclusion interpreted in expectation.
\end{lemma}

\begin{proof}
The reduction was already described in \cite[Section 3.7]{KYY27}, but for completeness, we prove it here. Below, we prove the deterministic case, as the randomized case can be proved very similarly. We solve online coloring in the following algorithm:  
\begin{algorithmbox2}
Let $I$ be an instance of the S-T problem where $|S| = n$. Here, letting $S = \{s_1, \dots, s_n\}$, the vertex $s_i$ corresponds to the $i$-th earliest vertex colored by First-Fit in the following step (1), and the vertices in $T$ correspond to those not colored by First-Fit.

\vspace{0.7em}

\noindent
When a new vertex $v \in V$ arrives:

\begin{enumerate}
\item[(1)] If $v$ can be colored by some of colors $1, \dots, \lceil n/\mu \rceil$, color $v$ using First-Fit.
\item[(2)] Otherwise, we put $v$ into the instance $I$, along with all its incident edges (to the previously arrived vertices). Then, if this vertex is assigned color $c$ in the S-T problem instance $I$, we color $v$ with color $c + \lceil n/\mu \rceil$ in the original online coloring problem.
\end{enumerate}
\end{algorithmbox2}

Note that the edges $\{u, v\} \in E$ (where $u$ comes before $v$) are not added to the S-T problem when $v$ is colored by First-Fit. This means that the graph in the S-T problem is created by removing some edges from $G$ and adding some isolated vertices. However, even after removing edges and adding isolated vertices, the created graph remains in the desired class $\mathcal{X}$.

Hence,  we use at most $x$ colors in the S-T problem (by the assumption of this lemma), so we use at most $x + \lceil n/\mu \rceil$ colors in total. Also, no adjacent vertices are assigned the same color, as each edge in $G$ which connects two vertices outside First-Fit is preserved in the S-T problem.
\end{proof}

\paragraph{Conclusion.} Thus, when studying online coloring for 3-colorable graphs, it suffices to consider algorithms for the S-T problem for 3-colorable graphs. For example, a deterministic algorithm to solve the S-T problem for 3-colorable graphs with $O(\mu^2 \log |T|)$ colors is known \cite[Lemma 3.16]{KYY27}. This implies that 3-colorable graphs can be deterministically colored online with at most $O(\mu^2 \log n) + \lceil n/\mu \rceil$ colors, and with parameter $\mu = (n / \log n)^{1/3}$, we obtain a bound of $O(n^{2/3} \log^{1/3} n)$ colors, which is the same as Kierstead’s result \cite{Kie98b}.

\section{Deterministic Online Coloring}\label{sec:3}

In this section, we give, for every fixed $\varepsilon > 0$, a deterministic algorithm to color 3-colorable graphs online with $O(n^{1/2+\varepsilon})$ colors. This algorithm does not necessarily run in polynomial time.

\subsection{Historical Background}\label{sec:3.1}

First, we describe how the problem of online coloring 3-colorable graphs was studied. In 1998, Kierstead \cite{Kie98b} gave a deterministic algorithm that uses $O(n^{2/3} \log^{1/3} n)$ colors. This was later reorganized and extended by Kawarabayashi, Yoneda, and Yoneda in 2025 \cite{KYY27} in the context of the S-T problem; as we mentioned in the previous section, we need to solve the S-T problem where the graph is 3-colorable.

\paragraph{Previous approach.} Most of the previous approaches, including Kierstead's deterministic algorithm for 3-colorable graphs \cite{Kie98b}, are based on the idea that exploits the structure of 3-colorable graphs to reduce the number of colors used. For example, \cite{Kie98b} used the following observation:

\begin{algorithmbox}
    \begin{itemize}
        \item  Consider $x, y, z \in T$ where $y$ and $z$ are adjacent. Then, in any 3-coloring of $G$, at least one of $y$ or $z$ has a color different from that of $x$. Hence, either $S_y := N_S(x) \cap N_S(y)$ or $S_z := N_S(x) \cap N_S(z)$ is monochromatic in this 3-coloring (see \autoref{fig:3-kierstead} (a)).
        \item If $S_y$ (or $S_z$) is monochromatic, then the set of future vertices $T' \subseteq T$ that neighbors at least one vertex in $S_y$ (or $S_z$) is bipartite (see \autoref{fig:3-kierstead} (b)). Note that bipartite graphs can be efficiently colored online with $O(\log |T'|)$ colors.
    \end{itemize}
\end{algorithmbox}

\begin{figure}[!b]
    \centering
    \includegraphics[width=\linewidth]{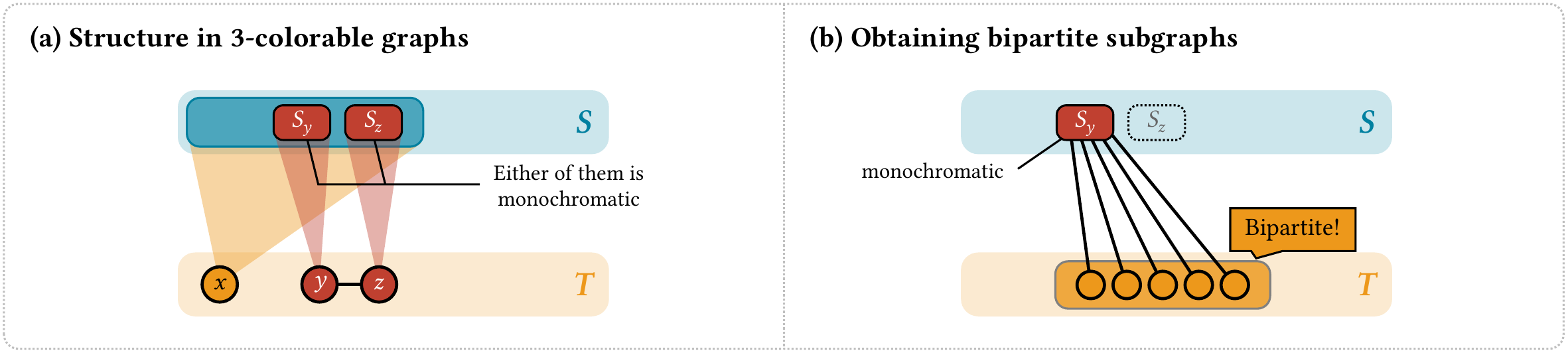}
    \caption{(a) The structure created in Kierstead's approach. (b) The bipartite subgraph created in Kierstead's approach.}
    \label{fig:3-kierstead}
\end{figure}

\noindent
However, the issue is that we can only guarantee $|S_y|, |S_z| \geq |S|/(2\mu^2)$, even with clever casework. This is why Kierstead spent $O(\mu^2 \log |T|)$ colors to solve the S-T problem for 3-colorable graphs.\footnote{With a parameter setting $\mu = (n / \log n)^{1/3}$ and \autoref{lem:s-t-problem}, a deterministic online coloring algorithm for 3-colorable graphs that uses $O(n^{2/3} \log^{1/3} n)$ colors follows directly.}

\paragraph{Odd girth.} On the other hand, recently, progress was made by Yoneda and Yoneda \cite{YY26}, who considered online coloring for graphs without short odd cycles.

\begin{theorem}[\cite{YY26}] \label{thm:3-odd-girth}
    For every fixed $\varepsilon > 0$, there is a constant $\ell_{\mathrm{max}}(\varepsilon) \in \{1, 3, 5, \dots\}$ such that graphs without odd cycles of length at most $\ell_{\mathrm{max}}(\varepsilon)$ can be deterministically colored online using $O(n^{\varepsilon})$ colors.
\end{theorem}

\noindent
In the context of 3-colorable graphs, this result can be used in a way that ``colors the graph effectively (with $O(n^{\varepsilon})$ colors), or finds a short odd cycle''. This is because, if a short odd cycle $q_1 \to \dots \to q_\ell \to q_1$ is found on $T$, then for any 3-coloring of $G$, all three colors $1$, $2$, and $3$ appear in at least one of $q_1, \dots, q_\ell$; this information may be useful for coloring future vertices. However, no previous approach successfully uses the odd girth idea and achieves $\widetilde{O}(n^{2/3-\varepsilon})$ colors.
\subsection{The New Approach: Overview}\label{sec:3.2}

In this paper, we consider a different approach. Instead of extracting structural properties of 3-colorable graphs, we directly assess the number of possible color assignments of $S$ in 3-coloring of $G$. First, let
\begin{equation*}
    \mathcal{L} \subseteq \{\varphi: S \to [3]\} \ (= [3]^S)
\end{equation*}
\noindent
and define \emph{flexibility} as $F^{\text{easy}}(\mathcal{L}) = |\mathcal{L}|$, which is the number of possible ways to color $S$ (although we use a different flexibility formula, which will be discussed in \autoref{sec:3.3}, it provides useful intuition for our approach). Then, in the S-T problem, $F^{\text{easy}}(\mathcal{L})$ is initially $3^{|S|}$, but may decrease with each arrival of a new vertex $v \in T$.

\begin{figure}[!b]
    \centering
    \includegraphics[width=\linewidth]{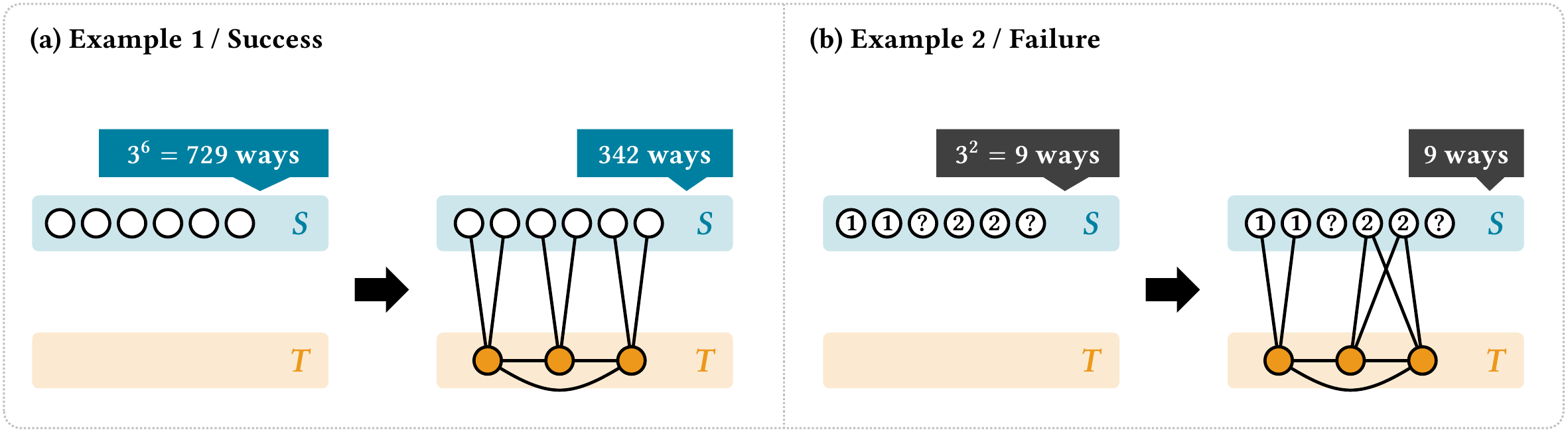}
    \caption{Two examples of the change in the number of color choices for $S$. In (b), assume that the colors of four out of six vertices are already decided.}
    \label{fig:3-flex-change}
\end{figure}

\paragraph{Our goal.} Our goal is to show that whenever we need to use a set of new online colors, the flexibility for the color assignments of $S$ decreases by a significant factor. Since $F^{\text{easy}}(\mathcal{L}) \geq 1$, this yields a bound of number of times that uses new online colors.

To this end, we combine it with the odd girth algorithm (\autoref{thm:3-odd-girth}), because having a small odd cycle in $T$ often leads to a decrease in flexibility (\autoref{fig:3-flex-change} (a)). The intuitive reasons are as follows: if an odd cycle $q_1 \to \cdots \to q_\ell \to q_1$ appears in $T$, in any 3-coloring of $G$ and for any color $c \in \{1, 2, 3\}$, at least one of $q_1, \dots, q_\ell$ has the color $c$. This means at least one of $N_S(q_1), \dots, N_S(q_\ell)$ does not contain color $c$, which may narrow down the number of options in $\mathcal{L}$.

Ideally, consider the case in which one can reduce the flexibility by a factor of $3^{|N_S(v)|}$ $(v \in T)$ for each appearance of a short odd cycle. Due to $|N_S(v)| \geq |S|/\mu$ and $|S| = n$ in the S-T problem, we are only required to run the \cite{YY26} algorithm $O(\mu)$ times, yielding $O(\mu \cdot n^{\varepsilon})$ colors in total. Since we use $\mu = \lceil n^{1/2} \rceil$, it is enough to achieve $\widetilde{O}(n^{1/2+\varepsilon})$ colors.

\paragraph{Multi-bin approach.} However, this direction fails in the following scenario: for every 3-coloring $\phi \in \mathcal{L}$, all vertices in $N_S(q_1)$ have color $1$, and all vertices in $N_S(q_2), \dots, N_S(q_\ell)$ have color $2$. As shown in \autoref{fig:3-flex-change} (b), this case does not decrease the flexibility even though an odd cycle appears. Therefore, we take the ``multi-bin approach'' as follows.

Prepare $n^{o(1)}$ bins $B_1, B_2, \dots$, where each vertex $v \in T$ is supposed to be put into exactly one bin. If we select the bin wisely, we can show that the appearance of a short odd cycle in an (induced subgraph of) bin yields a decrease in flexibility by a significant factor (see \autoref{lem:3-flex-mult}). For example, in the \autoref{fig:3-flex-change} (b) case, putting $q_1$ into Bin $1$ and putting $q_2, \dots, q_\ell$ into Bin 2 or later resolves the issue (no short odd cycle appears within each bin).
\subsection{Flexibility}\label{sec:3.3}

In \autoref{sec:3.2}, we introduced flexibility $F^{\text{easy}}(\mathcal{L}) = |\mathcal{L}|$. However, it is far from optimal. Consider the ``best-case scenario'' that, for a new vertex $v \in T$, its color $c$ $(\in [3])$ (in a 3-coloring of $G$) happens to be the one that reduces the flexibility the most among the three possible choices. If we use $F^{\text{easy}}$, even in the best scenario, the flexibility may only be reduced by a factor of $2/3$.

For example, suppose that (i) $N_S(v)$ is monochromatic for every coloring $\phi \in \mathcal{L}$, (ii) for each color $c' \in [3]$, $N_S(v)$ consists of color $c'$ in exactly one third of colorings in $\mathcal{L}$. In this case, regardless of the color of $v$, exactly $2/3$ of $\mathcal{L}$ remains consistent. Since $F^{\text{easy}}(\mathcal{L}) = 3^{|S|}$ at the beginning, this means we only obtain an $O(|S|)$ upper bound for the number of best-case events.

However, with using the following flexibility formula $\mathcal{F}(\mathcal{L})$, we obtain an $O(\lambda \mu)$ bound where $\lambda = n^{o(1)}$, which is much better than the previous one. The crux is to consider the set of available colors for each $s \in S$; their Cartesian product is called a ``box''.

\subsubsection{Definition of Flexibility}

\begin{definition}
    The set of 3-colorings $\mathcal{B} \subseteq [3]^S$ is called a \textbf{box} if it can be expressed as
    \begin{equation*}
        \mathcal{B} = \{\varphi : S \to [3] \mid \text{$\varphi(s) \in A_s$ for all $s \in S$}\}
    \end{equation*}
    with non-empty sets $A_s \subseteq [3]$ $(s \in S)$. We write $A_s(\mathcal{B})$ for the set $A_s$ for the box $\mathcal{B}$. With a fixed parameter $\lambda \geq 1$ that will be defined later, the ``weight'' of the box $\mathcal{B}$ is defined as
    \begin{equation*}
        w(\mathcal{B}) := \exp\left(\lambda \cdot \frac{\mu}{|S|} \cdot \sum_{s \in S} (|A_s(\mathcal{B})| - 1)\right).
    \end{equation*}
\end{definition}

\begin{figure}[t]
    \centering
    \includegraphics[width=\linewidth]{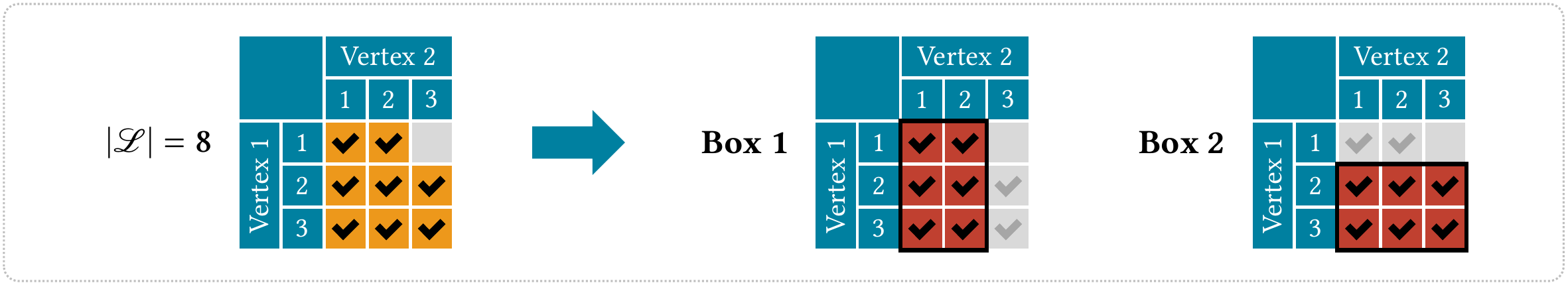}
    \caption{An example of covering $\mathcal{L}$ when $(|S|, \mu, \lambda) = (2, 1, 1)$ and $\mathcal{L} = [3]^2 \setminus \{(1, 3)\}$. The total weight is $2e^{1.5}$. A better cover consisting of three boxes exists, whose total weight is $e + 2e^{0.5}$ $(< 2e^{1.5})$.}
    \label{fig:3-box}
\end{figure}

\begin{definition} \label{def:3-flex}
    For a set of 3-colorings $\mathcal{L} \subseteq [3]^S$, its flexibility $F(\mathcal{L})$ is the minimum value of $\sum_{i=1}^k w(\mathcal{B}_i)$ over all finite lists of boxes $\mathcal{B}_1, \dots, \mathcal{B}_k$ such that $\mathcal{L} \subseteq \mathcal{B}_1 \cup \dots \cup \mathcal{B}_k$. An example is shown in \autoref{fig:3-box}.
\end{definition}

\begin{lemma} \label{lem:3-flex-bounds}
    For all non-empty $\mathcal{L} \subseteq [3]^S$, we have $1 \leq F(\mathcal{L}) \leq \exp(2\lambda \cdot \mu)$.
\end{lemma}

\begin{proof}
    $F(\mathcal{L}) \leq \exp(2\lambda \cdot \mu)$ follows by setting $\mathcal{B}_1 = [3]^S$ (note that $\mathcal{L} \subseteq \mathcal{B}_1$). Also, $F(\mathcal{L}) \geq 1$ holds because for every box $\mathcal{B}$, we have
    \begin{equation*}
        \sum_{s \in S} (|A_s(\mathcal{B})|-1) \geq 0,
    \end{equation*}
    \noindent
    and therefore $w(\mathcal{B}) \geq 1$ holds.
\end{proof}

\subsubsection{Why This Flexibility is Good}

Next, we explain why this flexibility formula is better. Note that, although this proposition is not directly used to prove the main result, this justifies the definition of flexibility. Also, some parts of the main proof use similar arguments to the proof below, so it may help readers.

\begin{proposition}
    Let $\mathcal{L} \subseteq [3]^S$ be a non-empty set of 3-colorings. Let $X \subseteq S$ be a set such that $|X| \geq |S|/\mu$. For $c \in [3]$, let $\mathcal{L}_c$ be the set of 3-colorings in $\mathcal{L}$ in which no vertex of $X$ receives $c$. Formally:
    \begin{equation*}
        \mathcal{L}_c := \{\varphi \in \mathcal{L} : \text{$\varphi(s) \neq c$ for all $s \in X$}\}.
    \end{equation*}
    Then, there exists $c \in [3]$ such that $F(\mathcal{L}_c) \leq 0.98 \cdot F(\mathcal{L})$.
\end{proposition}

\begin{proof}
    Let $\mathcal{B}_1, \dots, \mathcal{B}_k$ be the list of boxes that attains the flexibility $F(\mathcal{L})$. We consider a probability distribution on boxes: let $\mathcal{B}$ be a random box where $\mathcal{B} = \mathcal{B}_i$ with probability $w(\mathcal{B}_i) / F(\mathcal{L})$, for each $i \in [k]$ (note that the probabilities sum to $1$). To this end, we prove that there exists $c \in [3]$ such that
    \begin{equation} \label{eq:3-demo-1}
        \mathrm{Pr}\left[|\{s \in X : c \in A_s(\mathcal{B})\}| \geq \frac{|X|}{6}\right] \geq \frac{1}{6}.
    \end{equation}
    
    If this \autoref{eq:3-demo-1} is proved, then $F(\mathcal{L}_c) \leq 0.98 \cdot F(\mathcal{L})$ follows directly. The reason is as follows. Let $\mathcal{B}'_i$ be the box that color $c$ is removed from box $\mathcal{B}_i$ across all vertices in $X$.\footnote{If removing a color makes an $A_s$ empty, we omit $B_i'$ from the cover (i.e., we regard it as weight $0$).} Then, it is easy to see that $\mathcal{L}_c \subseteq \mathcal{B}'_1 \cup \dots \cup \mathcal{B}'_k$, which means that
    \begin{equation*}
        F(\mathcal{L}_c) \leq \sum_{i=1}^k w(\mathcal{B}'_i). 
    \end{equation*}
    \noindent
    \autoref{eq:3-demo-1} implies that the sum of weights $w(\mathcal{B}_i)$ for those satisfying $|\{s \in X : c \in A_s(\mathcal{B}_i)\}| \geq |X|/6$ is at least a $1/6$ fraction of the total weight. For such $\mathcal{B}_i$, we have
    \begin{equation*}
        \frac{w(\mathcal{B}'_i)}{w(\mathcal{B}_i)} \leq \exp\left(-\lambda \cdot \frac{\mu}{|S|} \cdot |\{s \in X : c \in A_s(\mathcal{B}_i)\}|\right) \leq \exp\left(-\frac{1}{6}\right).
    \end{equation*}
    Therefore, $\sum_{i=1}^k w(\mathcal{B}'_i) \leq (\frac{5}{6} + \frac{1}{6} \cdot e^{-1/6}) \cdot \sum_{i=1}^k w(\mathcal{B}_i) = (\frac{5}{6} + \frac{1}{6} \cdot e^{-1/6}) \cdot F(\mathcal{L}) \ (\leq 0.98 \cdot F(\mathcal{L}))$. It remains to prove \autoref{eq:3-demo-1}. First, the following property holds.
    \begin{equation*}
        \sum_{c=1}^3 \mathbb{E}[|\{s \in X : c \in A_s(\mathcal{B})\}|] \geq |X|.
    \end{equation*}
    This is because, for every box $\mathcal{B}$, we have $\sum_{c=1}^3 |\{s \in X : c \in A_s(\mathcal{B})\}| = \sum_{s \in X} |A_s(\mathcal{B})| \geq |X|$, where the equality is due to double counting. Therefore, there exists $c \in [3]$ such that
    \begin{equation*}
        \mathbb{E}[|\{s \in X : c \in A_s(\mathcal{B})\}|] \geq \frac{|X|}{3}.
    \end{equation*}
    In general, for a random variable $Z$ such that $0 \leq Z \leq |X|$ and $\mathbb{E}[Z] \geq |X|/3$, it must hold $\mathrm{Pr}[Z \geq |X|/6] \geq 1/6$. Therefore, \autoref{eq:3-demo-1} holds.
\end{proof}
\subsection{Algorithm Part I: Framework}\label{sec:3.4}

Now, we describe how to solve the S-T problem for 3-colorable graphs, where $|S| = n, |T| \leq n$, using $O(\mu \cdot n^{\varepsilon})$ colors. For the remainder of this section, we denote by $\mathcal{L} \subseteq [3]^S$ the current set of possible ways to color $S$ when 3-coloring $G$ (in the S-T problem).

As discussed in \autoref{sec:3.2}, the core idea is to use the short odd-cycle algorithm (\autoref{thm:3-odd-girth}, \cite{YY26}). Let $\ell_{\mathrm{max}} := \ell_{\mathrm{max}}(\varepsilon/2)$ where $\ell_{\mathrm{max}}(\cdot)$ is defined in \autoref{thm:3-odd-girth}. Since using only one bin sometimes fails, we prepare bins $B_1, \dots, B_m \ (\subseteq T)$, initially empty, where $m = n^{o(1)}$. Each arriving vertex will be put into a bin, and the vertices in different bins are colored using disjoint colors. When a new vertex $t \in T$ arrives, perform the following:

\begin{algorithmbox}
    \begin{enumerate}
        \item Choose $i \in [m]$ ``carefully'' and put $t$ into bin $B_i$, i.e., $B_i \gets B_i \cup \{t\}$. We describe how to choose $i$ in the next subsection.
        \item If $G[B_i]$ does not contain an odd cycle of length at most $\ell_{\mathrm{max}}$, we color $t$ using an algorithm for graphs without odd cycles of length at most $\ell_{\mathrm{max}}$ (\autoref{thm:3-odd-girth}).
        \item Otherwise, we color $t$ using a new color that is used only for this vertex. Then, we reset the bins: $B_1, \dots, B_m \gets \emptyset$. We will use completely new colors for the future vertices. (Here, the flexibility $F(\mathcal{L})$ is supposed to decrease by a certain amount, compared to immediately after the previous reset.)
    \end{enumerate}
\end{algorithmbox}

\paragraph{Number of rounds.}

A time interval between right after the reset occurs (or the beginning) and the next reset (or the end if it does not exist) is called a \emph{round}. It is important to bound the number of rounds, because of the following lemma.

\begin{lemma} \label{lem:3-num-colors}
    If at most $\mu \cdot n^{o(1)}$ rounds occur, then this algorithm uses $O(\mu \cdot n^{\varepsilon})$ colors.
\end{lemma}

\begin{proof}
    In each round, each bin uses $O(n^{\varepsilon/2})$ colors, even if we include one extra color in Step 3. Therefore, we use (number of rounds) $\cdot m \cdot O(n^{\varepsilon/2}) = O(\mu \cdot n^{\varepsilon})$ colors due to $m = n^{o(1)}$.
\end{proof}

\paragraph{The plan.} By \autoref{lem:3-num-colors}, the only remaining step is to bound the number of rounds. To obtain a bound, we prove the following:
\begin{quote}
    After each round, the flexibility becomes smaller by a factor of $1 - 1/n^{o(1)}$. Formally, let $\mathcal{L}_0$ be the value of $\mathcal{L}$ at the beginning of a round. If this round ends due to an odd cycle $q_1 \to \dots \to q_\ell \to q_1$ appeared inside a single bin, then $\frac{F(\mathcal{L})}{F(\mathcal{L}_0)} \leq 1 - 1/n^{o(1)}$.
\end{quote}
If this is proved, we can directly show that there are at most $\mu \cdot n^{o(1)}$ rounds, when setting $\lambda = n^{o(1)}$ (the parameter for defining flexibility; the exact value will be discussed in \autoref{sec:3.6}). This is due to $1 \leq F(\mathcal{L}) \leq \exp(\mu \cdot n^{o(1)})$ by \autoref{lem:3-flex-bounds}.
\subsection{Algorithm Part II: Choosing Bins}\label{sec:3.5}

In this subsection, we discuss how to choose bins so that we can achieve $\frac{F(\mathcal{L})}{F(\mathcal{L}_0)} \leq 1 - 1/n^{o(1)}$. We begin with the division lemma, which is required for the main proof.

\subsubsection{Division Lemma}

\begin{lemma} \label{lem:3-grouping}
    Let $S$ be a finite set. Let $p \in [0, 1]$ and $m \geq 3$ be parameters satisfying $p < |S|^{-\ell_{\mathrm{max}} / \lfloor \log_3 m\rfloor}$. Let $\varphi: S \to [3]$ be a random 3-coloring (with an arbitrary distribution). Then, there exists a way to divide $S$ into $m$ disjoint (possibly empty) sets $S_1, \dots, S_m \subseteq S$ such that, for all $i \in [m]$ and for all $\ell \in \{1, \dots, \ell_{\mathrm{max}}\}$, we have:
    \begin{equation*}
        \mathrm{Pr}\left[\varphi(s_1) = \dots = \varphi(s_\ell)\right] > p, \quad \text{for all $s_1, \dots, s_\ell \in S_i$}.
    \end{equation*}
    \noindent
\end{lemma}

\begin{figure}[t]
    \centering
    \includegraphics[width=\linewidth]{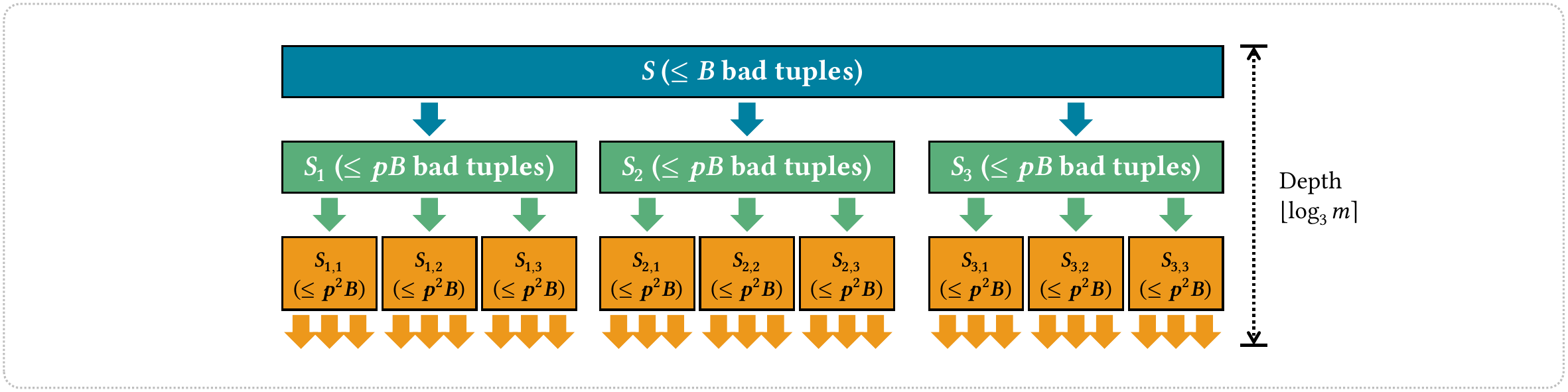}
    \caption{An illustration of the proof technique used in the division lemma.}
    \label{fig:3-division}
\end{figure}

\begin{proof}
    Obviously, it suffices to consider the case $\ell = \ell_{\mathrm{max}}$. We call a tuple $(s_1, \dots, s_\ell)$  ($s_i \in S$ for each $i$) \emph{bad} in $S$ if it satisfies $\mathrm{Pr}[\varphi(s_1) = \dots = \varphi(s_\ell)] \leq p$.
    
    Suppose that $S$ contains $B$ bad tuples. Then, there is a way to divide $S$ into three disjoint sets $S_1, S_2, S_3$ so that each $S_i$ contains at most $pB$ bad tuples. This can be shown as follows:
    \begin{algorithmbox2}
        First, obviously we have
        \begin{equation*}
            \sum_{\text{$(s_1, \dots, s_\ell)$: bad}} \mathrm{Pr}\left[\varphi(s_1) = \dots = \varphi(s_\ell)\right] \leq pB.
        \end{equation*}
        Therefore, by linearity of expectation, we have the following:
        \begin{equation*}
            \mathbb{E}\left[\text{number of bad tuples $(s_1, \dots, s_\ell)$ such that $\varphi(s_1) = \dots = \varphi(s_\ell)$}\right] \leq pB.
        \end{equation*}
        This means that there exists a 3-coloring $\varphi^*: S \to [3]$ such that
        \begin{equation*}
            \left(\text{number of bad tuples $(s_1, \dots, s_\ell)$ such that $\varphi^*(s_1) = \dots = \varphi^*(s_\ell)$}\right) \leq pB.
        \end{equation*}
        \noindent
        Let us divide the set $S$ into three sets $S_1, S_2, S_3$ so that 
        \begin{equation*}
            S_i := \{s \in S : \varphi^*(s) = i\} \quad (i \in [3]).
        \end{equation*}
        Then, for each $i \in [3]$, the number of bad tuples $(s_1, \dots, s_\ell)$ in $S_i$ is at most $pB$.
    \end{algorithmbox2}
    We can apply the same argument recursively on each of $S_1, S_2, S_3$: if $S_i$ contains $B_i$ bad tuples, we can divide $S_i$ into three sets $S_{i,1}, S_{i,2}, S_{i,3}$ so that each set contains at most $pB_i \leq p^2 B$ bad tuples (see \autoref{fig:3-division}). If we apply the recursion up to depth $d := \lfloor \log_3 m \rfloor$, we can divide $S$ into $3^d \leq m$ sets so that each set contains at most $p^d B$ bad tuples. Here, since $B \leq |S|^{\ell} = |S|^{\ell_{\mathrm{max}}}$ and $p < |S|^{-\ell_{\mathrm{max}}/\lfloor \log_3 m \rfloor}$, we have $p^d B < 1$. Since the number of bad tuples must be an integer, each set contains zero bad tuples. Hence, \autoref{lem:3-grouping} follows.
\end{proof}

\subsubsection{Choosing Bins}

\paragraph{Preparation.} We now describe how to choose bins. Let $\mathcal{B}_1, \dots, \mathcal{B}_k$ be a collection of boxes attaining flexibility $F(\mathcal{L}_0)$. For each $i \in [k]$, let $\varphi_i : S \to [3]$ be a 3-coloring defined by $\varphi_i(s) = \min A_s(\mathcal{B}_i)$ for each $s \in S$. In addition, let $I$ be a random variable satisfying
\begin{equation*}
    \Pr\left[I = i\right] = \frac{w(\mathcal{B}_i)}{F(\mathcal{L}_0)} \text{ for each $i \in [k]$};
\end{equation*}
\noindent
We define a random 3-coloring $\varphi = \varphi_I$. Note that there are at most $k$ types of coloring $\varphi$ that occur with non-zero probability.

\paragraph{Choosing a bin.} At the beginning of each round, we apply \autoref{lem:3-grouping} to the random 3-coloring $\varphi$ to obtain a way to divide $S$ into $m$ disjoint sets $S_1, \dots, S_m \subseteq S$ such that, for all $i \in [m]$ and for all $\ell \in \{1, \dots, \ell_{\mathrm{max}}\}$,
\begin{equation*}
    \mathrm{Pr}\left[\varphi(s_1) = \dots = \varphi(s_\ell)\right] > p, \quad \text{for all $s_1, \dots, s_\ell \in S_i$}.
\end{equation*}
The specific values of the parameters $m \geq 3$ (the number of bins) and $p \in [0, 1]$ will be defined later. However, they must satisfy $p < n^{-\ell_{\mathrm{max}}/\lfloor \log_3 m \rfloor}$ due to the assumption of \autoref{lem:3-grouping}. After that, for each arriving vertex $t \in T$, there exists $i \in [m]$ such that
\begin{equation*}
    |N_{S_i}(t)| \geq \frac{|S|}{m\mu};
\end{equation*}
\noindent
this is due to $|N_S(t)| \geq \frac{|S|}{\mu}$. We choose the smallest such $i$ and put $t$ into bin $B_i$. \emph{Note that the entire procedure, including dividing the set $S$ via \autoref{lem:3-grouping} and choosing bins, is deterministic.}\footnote{The choice of the coloring $\varphi^*$ in the proof of \autoref{lem:3-grouping} can be made deterministic by brute-forcing all possible colorings $\varphi$ that occur with non-zero probability.}

\paragraph{When an odd cycle appears.} Suppose that an odd cycle $q_1 \to \dots \to q_\ell \to q_1$ $(\ell \leq \ell_{\mathrm{max}})$ appears in bin $B_i$. Let $X_j := N_{S_i}(q_j)$ for each $j \in [\ell]$. Then, we have $|X_j| \geq \frac{|S|}{m\mu}$, and the following holds:
\begin{equation} \label{eq:3-prob-bound-1}
    \mathrm{Pr}\left[\varphi(s_1) = \dots = \varphi(s_\ell)\right] > p, \quad \text{for all $s_1 \in X_1, \dots, s_\ell \in X_\ell$}.
\end{equation}
This is because all vertices in $X_1, \dots, X_\ell$ are contained in the same set $S_i$.
\subsection{Analysis}\label{sec:3.6}

\begin{lemma} \label{lem:3-prob-identity}
    The following inequality holds.
    \begin{equation*}
        \mathbb{E}\left[\sum_{c=1}^3 \prod_{j=1}^\ell |\{s \in X_j : \varphi(s) = c\}|\right] \geq p \prod_{j=1}^\ell |X_j|.
    \end{equation*}
\end{lemma}

\begin{proof}
    First, by the linearity of expectation, the following two values are the same.
    \begin{enumerate}
        \item[(a)] The sum of $\mathrm{Pr}[\varphi(s_1) = \dots = \varphi(s_\ell)]$ over all $s_1 \in X_1, \dots, s_\ell \in X_\ell$.
        \item[(b)] The expected number of $(s_1, \dots, s_\ell)$ with $s_1 \in X_1, \dots, s_\ell \in X_\ell$ such that $\varphi(s_1) = \dots = \varphi(s_\ell)$.
    \end{enumerate}
    By \autoref{eq:3-prob-bound-1}, the value (a) is at least $p \prod_{j=1}^\ell |X_j|$, so the value (b) is also at least $p \prod_{j=1}^\ell |X_j|$. Also, for a fixed coloring $\varphi^* : S \to [3]$, the number of $(s_1, \dots, s_\ell)$ with $s_1 \in X_1, \dots, s_\ell \in X_\ell$ such that $\varphi^*(s_1) = \dots = \varphi^*(s_\ell)$ is equal to $\sum_{c=1}^3 \prod_{j=1}^\ell |\{s \in X_j : \varphi^*(s) = c\}|$. The value (b) is the expectation of this value, so \autoref{lem:3-prob-identity} follows.
\end{proof}

\begin{lemma} \label{lem:3-prob-all}
    There exists $c \in [3]$ such that
    \begin{equation*}
        \mathrm{Pr}\left[\text{$|\{s \in X_j : \varphi(s) = c\}| \geq \frac{p}{6} |X_j|$ \ for all $j \in [\ell]$}\right] \geq \frac{p}{6}.
    \end{equation*}
\end{lemma}

\begin{proof}
    By \autoref{lem:3-prob-identity}, there exists $c \in [3]$ such that
    \begin{equation*}
        \mathbb{E}\left[\prod_{j=1}^\ell |\{s \in X_j : \varphi(s) = c\}|\right] \geq \frac{p}{3} \prod_{j=1}^\ell |X_j|.
    \end{equation*}
    This inequality can be rewritten as follows.
    \begin{equation*}
        \mathbb{E}\left[\prod_{j=1}^\ell \frac{|\{s \in X_j : \varphi(s) = c\}|}{|X_j|}\right] \geq \frac{p}{3}.
    \end{equation*}
    Here, for a random variable $Z$ satisfying $0 \leq Z \leq 1$ and $\mathbb{E}[Z] \geq p/3$, it must hold $\mathrm{Pr}[Z \geq p/6] \geq p/6$. This is because, otherwise, $\mathbb{E}[Z] \leq 1 \cdot \mathrm{Pr}[Z \geq p/6] + (p/6) \cdot \mathrm{Pr}[Z < p/6] < 1 \cdot (p/6) + (p/6) \cdot 1 = p/3$, a contradiction. Therefore, we have:
    \begin{equation*}
        \mathrm{Pr}\left[\prod_{j=1}^\ell \frac{|\{s \in X_j : \varphi(s) = c\}|}{|X_j|} \geq \frac{p}{6}\right] \geq \frac{p}{6}.
    \end{equation*}
    If the condition inside $\mathrm{Pr}[\cdot]$ (of the inequality above) holds, then $|\{s \in X_j : \varphi(s) = c\}|/|X_j| \geq p/6$ must hold for all $j \in [\ell]$. Hence, \autoref{lem:3-prob-all} follows.
\end{proof}

We will write a more ``direct'' version of \autoref{lem:3-prob-all} for the discussion to follow. The following corollary follows from \autoref{lem:3-prob-all} and that $X_j \subseteq N_S(q_j)$ and $|X_j| \geq |S|/(m\mu)$.

\begin{corollary} \label{lem:3-prob-all-2}
    There exists $c \in [3]$ such that
    \begin{equation*}
        \mathrm{Pr}\left[\text{$|\{s \in N_S(q_j) : \varphi(s) = c\}| \geq \frac{p}{6m} \cdot \frac{|S|}{\mu}$ \ for all $j \in [\ell]$}\right] \geq \frac{p}{6}.
    \end{equation*}
\end{corollary}

\paragraph{Evaluating the flexibility.}

The statement of \autoref{lem:3-prob-all-2} may finally make us feel that the flexibility $F(\mathcal{L})$ might always decrease by a certain amount. Here, we evaluate how much it decreases. Recall that we defined boxes $\mathcal{B}_1, \dots, \mathcal{B}_k$ so that they attain flexibility $F(\mathcal{L}_0)$, and the random 3-coloring $\varphi$ was defined according to these boxes.

\begin{lemma} \label{lem:3-flex-mult}
    The following inequality holds, provided that $1 - \ell \cdot \exp(-\lambda p/6m) > 0$.
    \begin{equation*}
        F(\mathcal{L}) \leq \left[1 - \frac{p}{6} \left\{1 - \ell \cdot \exp\left(-\frac{\lambda p}{6m}\right)\right\}\right] \cdot F(\mathcal{L}_0).
    \end{equation*}
\end{lemma}

\begin{proof}
    Let $c \in [3]$ be a color that satisfies \autoref{lem:3-prob-all-2}. Then, since $q_1 \to \dots \to q_\ell \to q_1$ is an odd cycle (which is not bipartite), for every 3-coloring of $G$, at least one of $q_1, \dots, q_\ell$ has color $c$. This means that, for every 3-coloring of $G$, at least one of $N_S(q_1), \dots, N_S(q_\ell)$ has no color $c$. Therefore, letting $\mathcal{B}'_{i,j}$ $(i \in [k], j \in [\ell])$ be the box that color $c$ is removed from box $\mathcal{B}_i$ across all vertices in $N_S(q_j)$, the following holds for all $i \in [k]$:
    \begin{equation} \label{eq:3-inclusion-1}
        \mathcal{L} \cap \mathcal{B}_i \subseteq \mathcal{B}'_{i,1} \cup \dots \cup \mathcal{B}'_{i,\ell}.
    \end{equation}
    
    Let $Z \subseteq [k]$ be the set of $i \in [k]$ such that the condition inside $\mathrm{Pr}[\cdot]$ of \autoref{lem:3-prob-all-2} holds with $\varphi = \varphi_i$. Formally, we define the following:
    \begin{equation*}
        Z = \left\{i \in [k] \biggm| \text{$|\{s \in N_S(q_j) : \varphi_i(s) = c\}| \geq \frac{p}{6m} \cdot \frac{|S|}{\mu}$ \ for all $j \in [\ell]$}\right\}.
    \end{equation*}
    Then, for $i \in Z$, each box $\mathcal{B}'_{i,j}$ $(j \in [\ell])$ has at least $\frac{p}{6m} \cdot \frac{|S|}{\mu}$ elements removed from $\mathcal{B}_i$. Therefore,
    \begin{equation*}
        \frac{w(\mathcal{B}'_{i,j})}{w(\mathcal{B}_i)} \leq \exp\left\{-\lambda \cdot \frac{\mu}{|S|} \cdot \left(\frac{p}{6m} \cdot \frac{|S|}{\mu}\right)\right\} = \exp\left(-\frac{\lambda p}{6m}\right).
    \end{equation*}
    By \autoref{eq:3-inclusion-1}, we also have
    \begin{equation*}
        \mathcal{L} \subseteq \left(\bigcup_{i \in Z} \bigcup_{j=1}^\ell \mathcal{B}'_{i,j}\right) \cup \left(\bigcup_{i \in [k] \setminus Z} \mathcal{B}_i\right),
    \end{equation*}
    and therefore we have
    \begin{equation*}
        F(\mathcal{L}) \leq \sum_{i \in Z} \sum_{j=1}^\ell w(\mathcal{B}'_{i,j}) + \sum_{i \in [k] \setminus Z} w(\mathcal{B}_i) = F(\mathcal{L}_0) - \sum_{i \in Z} \left\{w(\mathcal{B}_i) \cdot \left(1 - \sum_{j=1}^\ell \frac{w(\mathcal{B}'_{i,j})}{w(\mathcal{B}_i)}\right)\right\}.
    \end{equation*}
    We note that the equation part of the above expression can be derived from rearranging the formula using $F(\mathcal{L}_0) = \sum_{i \in [k]} w(\mathcal{B}_i)$. Also, by \autoref{lem:3-prob-all-2}, $\sum_{i \in Z} w(\mathcal{B}_i) \geq \frac{p}{6} \cdot F(\mathcal{L}_0)$ holds. Therefore:
    \begin{equation*}
        F(\mathcal{L}) \leq F(\mathcal{L}_0) - \frac{p}{6} \cdot F(\mathcal{L}_0) \cdot \left\{1 - \ell \cdot \exp\left(-\frac{\lambda p}{6m}\right)\right\},
    \end{equation*}
    and \autoref{lem:3-flex-mult} follows.
\end{proof}

\paragraph{Defining the parameters.}

Finally, we define the parameters $m$ (the number of bins), $\lambda$ (for defining the flexibility), and $p$. Let us define
\begin{equation*}
    m = 3^{\lceil \sqrt{\ln n} \rceil}, \quad p = \frac{1}{2} n^{-\ell_{\mathrm{max}} / \lfloor \log_3 m \rfloor}, \quad \lambda = \frac{6m \ln (2\ell_{\mathrm{max}})}{p}.
\end{equation*}
Then, the assumption on \autoref{lem:3-grouping} that $p < n^{-\ell_{\mathrm{max}} / \lfloor \log_3 m \rfloor}$ clearly holds, and by \autoref{lem:3-flex-mult}, we have $F(\mathcal{L}) \leq (1 - p/12) \cdot F(\mathcal{L}_0)$. It remains to evaluate the order of $p$ and $\lambda$. We have
\begin{equation*}
    m \leq 3 \cdot e^{(\ln 3) \sqrt{\ln n}}, \quad p = \frac{1}{2} n^{-\ell_{\mathrm{max}}/\lceil \sqrt{\ln n}\rceil} \geq \frac{1}{2} e^{-\ell_{\mathrm{max}} \sqrt{\ln n}},
\end{equation*}
and therefore
\begin{equation*}
    \lambda = \frac{6m \ln(2\ell_{\mathrm{max}})}{p} \leq 36 \cdot \ln (2\ell_{\mathrm{max}}) \cdot  e^{(\ell_{\mathrm{max}} + \ln 3) \sqrt{\ln n}}.
\end{equation*}
After all, we have $m = n^{o(1)}$, $p = 1/n^{o(1)}$, and $\lambda = n^{o(1)}$. Therefore, the goal is achieved: the S-T problem for 3-colorable graphs can be solved with $O(\mu \cdot n^\varepsilon)$ colors (\autoref{lem:3-s-t-problem}).

\begin{lemma} \label{lem:3-s-t-problem}
    For every fixed $\varepsilon > 0$, there exists a deterministic algorithm to solve the S-T problem for 3-colorable graphs with parameter $\mu \geq 1$ and $|S| = n, |T| \leq n$ using $O(\mu \cdot n^\varepsilon)$ colors.
\end{lemma}

\begin{proof}
    First, note that $m = n^{o(1)}$, $p = 1/n^{o(1)}$, and $\lambda = n^{o(1)}$. We show that at most $\mu \cdot n^{o(1)}$ rounds occur. By \autoref{lem:3-flex-bounds}, we have $\ln F(\mathcal{L}) \leq 2\lambda\mu$. Also, for each round ending with a reset, we have $F(\mathcal{L}) \leq (1-p/12) \cdot F(\mathcal{L}_0)$. Therefore,
    \begin{equation*}
        \ln F(\mathcal{L}) \leq \ln F(\mathcal{L}_0) + \ln(1-p/12) \leq \ln F(\mathcal{L}_0) - p/12,
    \end{equation*}
    due to $\ln x \leq x-1$ for all $x > 0$. Moreover, by \autoref{lem:3-flex-bounds}, $\ln F(\mathcal{L}) \geq 0$ always holds (as long as $G$ is 3-colorable). Therefore, at most $(24\lambda/p) \cdot \mu$ resets occur, so the number of rounds is at most
    \begin{equation*}
        (24\lambda/p) \cdot \mu + 1 = \mu \cdot n^{o(1)}.
    \end{equation*}
    \noindent
    By \autoref{lem:3-num-colors}, the algorithm uses $O(\mu \cdot n^{\varepsilon})$ colors to solve the S-T problem.
\end{proof}

\begingroup
\def\thetheorem{\ref{thm:1-main-1}}
\begin{theorem}
    For every fixed $\varepsilon > 0$, there exists a deterministic online coloring algorithm for 3-colorable graphs that uses $O(n^{1/2+\varepsilon})$ colors.
\end{theorem}
\addtocounter{theorem}{-1}
\endgroup

\begin{proof}
    Combining \autoref{lem:s-t-problem} and \autoref{lem:3-s-t-problem}, with a parameter $\mu \geq 1$, there exists a deterministic online coloring algorithm for 3-colorable graphs that uses $\lceil n/\mu \rceil + O(\mu \cdot n^\varepsilon)$ colors. With $\mu = \sqrt{n}$, an algorithm that uses $O(n^{1/2+\varepsilon})$ colors follows. The case where the final number of vertices $n$ is unknown is handled in \autoref{lem:2-n-is-unknown}.
\end{proof}

\section{Randomized Online Coloring}\label{sec:4}

In this section, we give, for every fixed $\varepsilon > 0$, a randomized algorithm to color 3-colorable graphs online with $O(n^{11/23+\varepsilon})$ colors. This algorithm runs in exponential time. Throughout this section, we assume that $n$ is sufficiently large.

\subsection{Historical Background}\label{sec:4.1}

\paragraph{Previous method.}

In 1992, Vishwanathan \cite{Vis92} presented a randomized online coloring algorithm for 3-colorable graphs that uses $\widetilde{O}(n^{1/2})$ colors. First, we explain how to achieve this bound. Here, we need to solve the S-T problem where the graph is 3-colorable, with $|S| = n, |T| \leq n$, and the parameter $\mu = n^{1/2}$ (due to \autoref{lem:s-t-problem}).

The main idea is that for each $s \in S$, its neighboring vertices $N_T(s)$ form a bipartite graph. By the result of Lov\'{a}sz, Saks, and Trotter \cite{LST89} as stated below, bipartite graphs can be colored online with $O(\log n)$ colors, which means that many vertices can be effectively colored.

\begin{theorem}[\cite{LST89}] \label{thm:4-lst89}
    There exists a deterministic online coloring algorithm for bipartite graphs that uses at most $2 \log_2 (n+1)$ colors, where $n$ is the number of vertices in the input graph.
\end{theorem}

Now, we describe how to solve the S-T problem. The crux is that we mark some of the vertices $s \in S$ and use each of them to color vertices in $N_T(s)$ by the bipartite-graph algorithm (\autoref{thm:4-lst89}).

\begin{algorithmbox}
\begin{enumerate}
\item First, mark each vertex $s \in S$ with probability $(3 \ln n) / n^{1/2}$, independently at random.
\item For each arriving vertex $v \in T$, suppose that there exists a marked vertex $s$ in $N_S(v)$. Then, we color $v$ using the bipartite-graph procedure that is used for coloring vertices in $N_T(s)$. Note that we use disjoint sets of colors for different $s$.
\end{enumerate}
\end{algorithmbox}

\begin{figure}[!b]
    \centering
    \includegraphics[width=\linewidth]{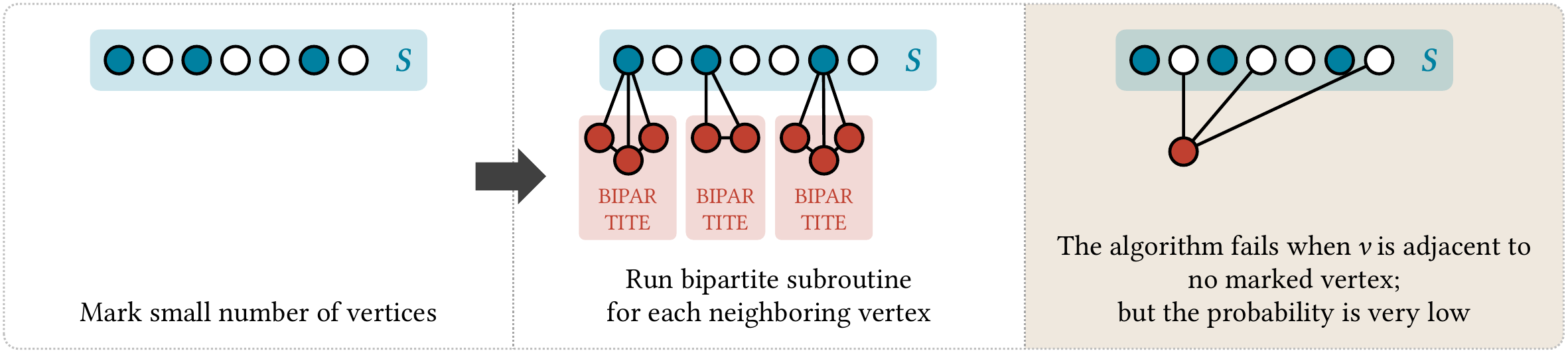}
    \caption{A sketch of the previous approach.}
    \label{fig:4-prev}
\end{figure}

See \autoref{fig:4-prev} for an illustration. Here, because $|N_S(v)| \geq n^{1/2}$ holds for each $v \in T$, the probability that $v$ has no marked neighbor is at most
\begin{equation*}
    \left(1 - \frac{3 \ln n}{n^{1/2}}\right)^{|N_S(v)|} \leq \frac{1}{n^3}.
\end{equation*}
Hence, the probability that the algorithm fails is at most $1/n^2$ (negligible). Since the expected number of marked vertices is $\widetilde{O}(n^{1/2})$, by \autoref{thm:4-lst89}, we use expected $\widetilde{O}(n^{1/2})$ colors in total.

\paragraph{Limitation.} The reason why this method cannot break the square-root barrier is that it only uses ``direct neighborhoods'' (i.e., distance-1 neighbors). To achieve $n^{1/2-\varepsilon}$ colors, we must solve the case where $|N_S(v)| = n^{1/2-\varepsilon}$. However, the graph is too sparse to rely on distance-1 neighbors. The previous method uses $O(\log n)$ colors per distance-1 neighbor of each marked vertex $s$, but consumes $\widetilde{O}(n^{1/2+\varepsilon})$ marked vertices. Therefore, we need distance-2 neighbors or more.
\subsection{Overview \& Banned Vertex Protocol}\label{sec:4.2}

\begin{figure}[t]
    \centering
    \includegraphics[width=\linewidth]{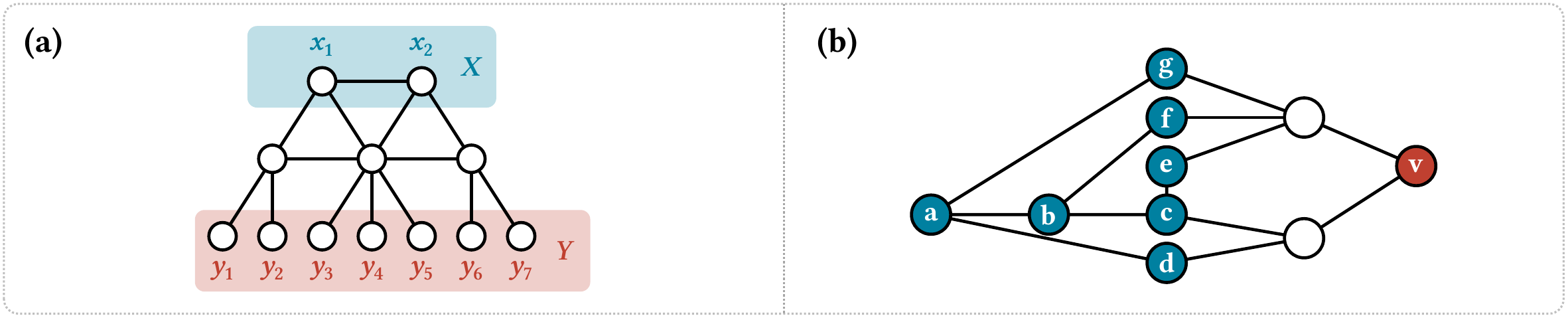}
    \caption{(a) An example that the number of color candidates in each vertex of $Y$ is reduced after knowing colors of $X$ in 3-colorings. (b) The structure that we aim to make in our algorithm.}
    \label{fig:4-sketch}
\end{figure}

First, consider the twelve-vertex graph in \autoref{fig:4-sketch} (a). This graph has a special property on 3-coloring that, if we know the color assignment (i.e., red/green/blue) of vertices in $X$, then there are always at most two possibilities for the colors of each vertex in $Y$. For example, if we know that $x_1$ is red and $x_2$ is blue, it is clear that $y_1$ is red or green. With this property, we only need $O(|X| \log n)$ colors to color all vertices in $Y$, as shown in the following lemma. Importantly, vertices in $Y$ do not need to be direct neighbors of $X$ (e.g., $Y$ is distance-2 neighbor of $X$ in \autoref{fig:4-sketch} (a)). Therefore, $|Y|$ can be large even with small $|X|$, that is, $|Y| \gg |N_S(v)| |X|$.

\begin{lemma}\label{lem:4-ban-lemma}
    Consider the setting where a 3-colorable graph $G$ is given online; there are two vertex sets $X, Y \subseteq V$ $(X \cap Y = \emptyset)$, and when each vertex arrives, we are informed that it belongs to $X$, $Y$, or neither. Suppose that (i) all vertices in $X$ arrive earlier than $Y$ and (ii) at each arrival of $y \in Y$, we can determine a function
    \begin{equation*}
        f_y: [3]^{X} \to [3]
    \end{equation*}
    \noindent
    such that, for every $\varphi: X \to [3]$, the color assigned to $y$ differs from $f_y(\varphi)$ in every proper 3-coloring of the already revealed graph that extends $\varphi$. Then, there exists a randomized online algorithm \textsc{Banned}$(X, Y)$ that colors vertices in $Y$ using $O(|X| \log n)$ colors in expectation.
\end{lemma}

\begin{proof}
    Consider the following algorithm:

    \begin{algorithmbox}
    \begin{enumerate}
        \item Let $\Phi$ $(\subseteq [3]^{X})$ be the set of possible color assignments on $X$ when 3-coloring the current graph $G$. For $r = 1, 2, 3, \dots$ and $c \in [3]$, let \textsc{Bipartite}$_{r, c}$ be an instance to color a bipartite graph online using $O(\log n)$ colors, where we use disjoint set of colors for different $(r, c)$. Initialize with $r \gets 1$, and $Y_1, Y_2, Y_3 \gets \emptyset$. Choose $\varphi$ uniformly at random from $\Phi$.
        \item For each arrival of vertex $v \in Y$, perform the following:
        \begin{enumerate}
            \item We add $v$ to $Y_{f_v(\varphi)}$.
            \item If any of $G[Y_1]$, $G[Y_2]$, or $G[Y_3]$ becomes non-bipartite, let $r \leftarrow r + 1$; $Y_1, Y_2, Y_3 \leftarrow \emptyset$, choose $\varphi$ uniformly at random from the current $\Phi$, and go back to (a). Otherwise, we color $v$ with \textsc{Bipartite}$_{r, f_v(\varphi)}$.
        \end{enumerate}
    \end{enumerate}
    \end{algorithmbox}
    
    By \autoref{thm:4-lst89}, it is trivial that we use $O(\log n)$ colors for each $r$, so the question is how large $r$ will be. Let $F_i$ be the upper bound for ``the expected final value of $r$'' when the algorithm starts at $|\Phi| = i$. Obviously, $F_1 = 1$. For $k \geq 2$, since $\varphi$ is selected uniformly at random, we have
    \begin{equation*}
        F_k \leq 1 + \frac{1}{k} \sum_{i=1}^{k-1} F_i.
    \end{equation*}
    \noindent
    The reason is as follows: for each $\varphi^* \in \Phi$, let $\mathrm{rank}_{\varphi^*}$ be the chronological order ranking of ``$\varphi^*$ becoming inconsistent in $G$'' among all $\Phi$. Then, $\mathrm{rank}_\varphi$ is chosen uniformly at random among $\{1, 2, \dots, k\}$. Finally, since $|\Phi| \leq 3^{|X|}$ and we can derive $F_k \leq (\text{the $k$-th harmonic number})$,
    \begin{equation*}
        \mathbb{E}[r] \leq F_{3^{|X|}} \leq 2 + |X| \ln 3 \leq 4|X|,
    \end{equation*}
    \noindent
    and \autoref{lem:4-ban-lemma} follows.
\end{proof}

\begin{corollary}\label{cor:4-ban-lemma}
    The same conclusion as \autoref{lem:4-ban-lemma} holds even for the following three relaxed conditions:
    \begin{itemize}
        \item[(a)] The sets $X$ and $Y$ may overlap.
        \vspace{-0.5em}
        \item[(b)] The vertices in $X \cup Y$ arrives in arbitrary order (i.e., condition (i) of \autoref{lem:4-ban-lemma} is relaxed).
        \vspace{-0.5em}
        \item[(c)] Whether each vertex belongs to $X$ is need not be known upon its arrival. For each vertex $x \in X$, it may be possible to know that the vertex $x$ belongs to $X$ at arbitrary time.
    \end{itemize}
    \noindent
    We still require that whether a vertex belongs to $Y$ is known upon its arrival. In addition, for each arrival of $y \in Y$, let $X_y$ be the ``current'' set of vertices that are known to belong to $X$. Then, the same as condition (ii) in \autoref{lem:4-ban-lemma}, it is guaranteed that we can determine the function $f_y : [3]^{X_y} \to [3]$.
\end{corollary}

\begin{proof}
    At the beginning, consider $X$ as $n$ isolated ``placeholder'' vertices. Then, fill one vertex of $X$ immediately after we know a vertex $v$ belongs to $X$ (i.e., after processing all vertices in $G$, there are $n - |X|$ $(\geq 0)$ placeholders remaining when we know all $|X|$ vertices belonging to $X$). Let $\Phi_{\text{final}}$ be the last set of $\Phi$ after receiving all vertices. Then $|\Phi_{\text{final}}| \geq 3^{n-|X|}$ and therefore
    \begin{equation*}
        \frac{|\Phi|}{|\Phi_{\text{final}}|} \leq 3^{|X|}.
    \end{equation*}
    \noindent
    By the harmonic number argument, the same as \autoref{lem:4-ban-lemma}, we reach the conclusion that $\mathbb{E}[r] \leq 4|X|$ and the expected number of colors used is $O(|X| \log n)$.
\end{proof}

\paragraph{Proof Sketch.} We now explain the sketch of our proof. The goal of our algorithm is to color a large number of vertices using \autoref{lem:4-ban-lemma} with $\mathbb{E}[|X|] = \widetilde{O}(n^{11/23+\varepsilon})$.

To this end, we create a structure shown in \autoref{fig:4-sketch} (b), and color $v$ using \autoref{lem:4-ban-lemma} (or otherwise using a small number of color palettes, since such a structure may not exist). In this structure, given the colors of all seven blue vertices ($a$--$g$), there are at most two color candidates for vertex $v$. To apply \autoref{lem:4-ban-lemma} for $v$, the key challenge is to reuse the same vertices for $a$--$g$ for different $v$'s; because otherwise, $|X|$ becomes too large. In \autoref{sec:4.4} and \autoref{sec:4.5}, we finally bound the number of choices for $a, b, c, d, e, f, g$ by $n^{1/23}, n^{2/23}, n^{5/23}, n^{11/23}, n^{11/23}, n^{11/23}, n^{11/23}$ in expectation, respectively.
\subsection{Preliminaries}\label{sec:4.3}

In the following subsections, we aim to solve the S-T problem with $|S| = n$, $|T| \leq n$, and $\mu = n^{12/23-\varepsilon}$ within $\widetilde{O}(n^{11/23+6\varepsilon})$ colors. Due to \autoref{lem:s-t-problem}, it is enough to show \autoref{thm:1-main-2}. Below, we give some important definitions that are required for the proof.

\paragraph{Representing Colors.} In the following subsections, we represent (online) color as tuples. A color $x = (x_1, x_2, \dots, x_a)$ and $y = (y_1, y_2, \dots, y_b)$ is different when $a \neq b$ or $x_i \neq y_i$ for some $i$.

\paragraph{Five-Phase Algorithm.} Our algorithm is based on a five-phase algorithm that consists of Phases 1 through 5. All vertices $v \in T$ proceed to Phase 1 and 2, and only some proceed to Phase 3 or later. Let $T_i$ be the vertices processed in Phase $i \in [5]$; $T = T_1 = T_2 \supseteq T_3 \supseteq T_4 \supseteq T_5$ holds. Note that we use the Banned Vertex Protocol in \autoref{lem:4-ban-lemma} in Phase 5.

\paragraph{Failing Procedure.} Our algorithm may return \textsc{Fail} before receiving the last vertex. In this case, as a fallback procedure, we use different colors for all the remaining vertices, so the number of colors used becomes $O(n)$. However, we will show that \textsc{Fail} occurs with probability less than $1/n$, which is negligible in terms of the expected number of colors used.

\paragraph{Parents and Tags.} In \autoref{sec:4.1}, we sampled $A = (a_1, \dots, a_{|A|})$ among $S$ and for each arriving vertex $v \in T$, we selected $a_i$ adjacent to $v$. We call $a_i$ the \emph{parent} of $v$ (i.e., all vertices processed in \textsc{Bipartite}$_1$ in \autoref{fig:4-prev} have the same parent). In our new algorithm, for each $v \in T$, we define different parents in Phases 1 through 4. Therefore, we call ``phase-$k$ parent of $v$'' $(k \in [4])$ and write $p_1(v), p_2(v), p_3(v)$, and $p_4(v)$ for each phase. Note that the Phase-$k$ parent of $v$ remains undefined if $v$ does not proceed to Phase $k$.

Furthermore, for each vertex $v$ and each phase $k$, we define a tag $\tau_k(v)$ as ``the assigned color in the hypothetical scenario when we run \textsc{Bipartite} among all vertices $v' \in T$ which have the same Phase-$k$ parent as $v$, that is, $p_k(v') = p_k(v)$''. Note that $\tau_k(v) = O(\log n)$ due to \autoref{thm:4-lst89} as the graph induced by the vertices with same Phase-$k$ parent is a bipartite graph.

\paragraph{Sampling Procedure.} For each vertex in $S$ and $T$, we define eight ``main'' random variables
\begin{equation*}
    \overline{A}_1(s), \overline{A}_2(s), \overline{B}_3(t), \overline{B}_4(t), \overline{C}_4(t), \overline{B}_5(t), \overline{C}_5(t), \overline{D}_5(t) \in \{0, 1\} \quad (s \in S, t \in T)
\end{equation*}
\noindent
as shown in \autoref{tab:4-sampling} (a). The values that each variable can take are either zero or one. In addition, we define seven ``auxiliary'' random variables for each $k = 1, 2, \dots$
\begin{equation*}
    A_2^{k}(s), B_3^{k}(t), B_4^{k}(t), C_4^{k}(t), B_5^{k}(t), C_5^{k}(t), D_5^{k}(t) \in \{0, 1\} \quad (s \in S, t \in T);
\end{equation*}
\noindent
\autoref{tab:4-sampling} (b) shows the details. The random variables are assigned immediately after receiving a new vertex, and do not change in the overall algorithm. All variables are independent.

\begin{table}[t]
    \centering
%
%

\begingroup
\small
\ifdefined\SamplingTableBox\else
  \newsavebox{\SamplingTableBox}
\fi
\begin{lrbox}{\SamplingTableBox}
\begin{tblr}{
  width = 60em, 
  colspec = { *{8}{Q[c,m]} },
  colsep = 10pt, rowsep = 1pt, 
  hline{1,3,11} = {1pt},
  vline{2,5} = {0.8pt,dotted},
}
  \SetCell[r=2]{c} Used in
    & \SetCell[c=3]{c} (a) Main variables & &
    & \SetCell[c=4]{c} (b) Auxiliary variables & & & \\
    & Variable & {Sampled\\from} & {Probability\\of $1$}
    & Variable & {Sampled\\from} & {Number of\\samples $k$} & {Probability\\of $1$} \\
  Phase 1 & $\overline{A}_1(s)$ & \SetCell[r=2]{c} $S$ & $n^{-11/23}$
    & --- & --- & --- & --- \\
  Phase 2 & $\overline{A}_2(s)$ & & $n^{-11/23}$
    & $A_2^k(s)$ & $S$ & $n^{11/23+2\varepsilon}$ & $n^{-11/23-\varepsilon}$ \\
  Phase 3 & $\overline{B}_3(t)$ & \SetCell[r=6]{c} $T$ & $n^{-10/23}$
    & $B_3^k(t)$ & \SetCell[r=6]{c} $T$ & $n^{10/23+2\varepsilon}$ & $n^{-10/23-\varepsilon}$ \\
  \SetCell[r=2]{c} Phase 4
    & $\overline{B}_4(t)$ & & $n^{-1/23}$
    & $B_4^k(t)$ & & $n^{1/23+2\varepsilon}$ & $n^{-1/23-\varepsilon}$ \\
    & $\overline{C}_4(t)$ & & $n^{-8/23}$
    & $C_4^k(t)$ & & $n^{8/23+2\varepsilon}$ & $n^{-8/23-\varepsilon}$ \\
  \SetCell[r=3]{c} Phase 5
    & $\overline{B}_5(t)$ & & $n^{-1/23}$
    & $B_5^k(t)$ & & $n^{1/23+2\varepsilon}$ & $n^{-1/23-\varepsilon}$ \\
    & $\overline{C}_5(t)$ & & $n^{-2/23}$
    & $C_5^k(t)$ & & $n^{2/23+2\varepsilon}$ & $n^{-2/23-\varepsilon}$ \\
    & $\overline{D}_5(t)$ & & $n^{-3/23}$
    & $D_5^k(t)$ & & $n^{3/23+2\varepsilon}$ & $n^{-3/23-\varepsilon}$ \\
\end{tblr}
\end{lrbox}%
\ifdim\wd\SamplingTableBox>\linewidth
  \resizebox{\linewidth}{!}{\usebox{\SamplingTableBox}}%
\else
  \usebox{\SamplingTableBox}%
\fi
\endgroup
    \caption{Sampling parameters for the five phases.}
    \label{tab:4-sampling}
\end{table}

\begin{definition}
    We write $s \in \overline{A}_1$ when $\overline{A}_1(s) = 1$ and $s \notin \overline{A}_1$ when $\overline{A}_1(s) = 0$. The same also holds for the other fourteen variables.
\end{definition}

\begin{lemma}[Two-Hit Lemma]\label{lem:4-two-hit-lemma}
    Let $d \in \{1, 2, 3\}$ (especially we use $d = 1$ in Phase 2 and 3) and let $U_1, \dots, U_d$ be sets. Let $0 < \alpha_1, \dots, \alpha_d < 1$ be constants. Assume that for each $t$ $(\in \{1, \dots, d\})$, we sample two types of variables as follows, which is similar to that of \autoref{tab:4-sampling}:
    \begin{algorithmbox}
        \begin{itemize}
            \item Main Sample: sample $\overline{E}_t$ from $U_t$ with probability $n^{-\alpha_t}$. All membership decisions are independent.
            \item Auxiliary Sample: sample $E_t^{i_t}$ from $U_t$ with probability $n^{-\alpha_t-\varepsilon}$, where $i_t \in \{1, \dots, n^{\alpha_t + 2\varepsilon}\}$. All membership decisions are independent.
        \end{itemize}
    \end{algorithmbox}
    \noindent
    In addition, a set $K \subseteq U_1 \times \cdots \times U_d$ and $x = (x_1, \dots, x_d)$ $(x_i \in U_i)$ are given, where $x_i \neq k_i$ holds for every $i$ and $(k_1, \dots, k_d) \in K$. Then, at least one of the following holds with probability at least $1 - n^{-3}$:
    \begin{itemize}
        \item[(a)] Let $\mathrm{hit}^{i_1, \dots, i_d}(v) = \text{true}$ if and only if $v \in E_1^{i_1} \times \cdots \times E_d^{i_d}$. Then, there exists an auxiliary sample index $i_1, \dots, i_d$ such that
        \begin{equation}\label{eq:4-two-hits-lemma-1}
            \left\{
            \begin{aligned}
                &\mathrm{hit}^{i_1, \dots, i_d}(x) = \text{true}, \\
                &\mathrm{hit}^{i_1, \dots, i_d}(x') = \text{false}
                \quad \text{for all } x' \in K.
            \end{aligned}
            \right.
        \end{equation}
        \item[(b)] Let $\mathrm{hit}(v) = \text{true}$ if and only if $v \in \overline{E}_1 \times \cdots \times \overline{E}_d$. Then, there exists an $x' \in K$ that $\mathrm{hit}(x') = \text{true}$.
    \end{itemize}
\end{lemma}

\begin{proof}
    Let $\rho$ be the probability that $\mathrm{hit}^{1, \dots, 1}(x') = \text{true}$ for some $x' \in K$. Due to the following two, \autoref{lem:4-two-hit-lemma} holds.
    
    \begin{itemize}
        \item When $\rho > 1/2$, the probability that (b) holds is greater than $1 - n^{-3}$. The reasons are as follows: first, the only difference between Main and Auxiliary samples is the sampling probability; the former is $n^\varepsilon$ times higher than the latter. Thus, the probability that the main sample hits for some $x' \in K$ is at least as large as the probability that $\mathrm{hit}^{i, \dots, i}(x') = \text{true}$ for some $i \in \{1, \dots, n^\varepsilon\}$ and some $x' \in K$. Therefore, the probability that (b) fails is at most $(1-\rho)^{(n^\varepsilon)} < n^{-3}$.
        
        \item When $\rho \leq 1/2$, the probability that (a) holds is greater than $1 - n^{-3}$. The reasons are as follows: let $x = (x_1, \dots, x_d)$. For each dimension $t \in \{1, \dots, d\}$, let $I_t = [I_{t, 1}, \dots, I_{t, |I_t|}]$ be the increasing list of indices $i_t$ that satisfies $x_t \in E_t^{i_t}$. Let $\text{cnt} = \min(|I_1|, \dots, |I_d|)$.
        
        Then, we can derive $\Pr[|I_t| < n^\varepsilon/2] < e^{-n^\varepsilon/8} < n^{-4}/3$ via Chernoff bound, and by $d \leq 3$, we have $\Pr[\text{cnt} < n^\varepsilon/2] < n^{-4}$. Now, assume that $\text{cnt} \geq n^\varepsilon/2$, and consider probability that
        \begin{equation}\label{eq:4-two-hits-lemma-2}
            \left\{
            \begin{aligned}
                &\mathrm{hit}^{I_{1,j}, \dots, I_{d,j}}(x) = \text{true}, \\
                &\mathrm{hit}^{I_{1,j}, \dots, I_{d,j}}(x') = \text{false}
                \quad \text{for all } x' \in K.
            \end{aligned}
            \right.
        \end{equation}
        \noindent
        fails for all $j \in [\text{cnt}]$. Since the first equation in \autoref{eq:4-two-hits-lemma-2} always holds, this is equivalent to the probability that
        \begin{equation}\label{eq:4-two-hits-lemma-3}
            \mathrm{hit}^{I_{1,j}, \dots, I_{d,j}}(x') = \text{false}
                \quad \text{for all } x' \in K.
        \end{equation}
        \noindent
        fails for all $j \in [\text{cnt}]$. Since $x_t \neq k_t$ for every $t$ and every $(k_1, \dots, k_d) \in K$, the probability that \autoref{eq:4-two-hits-lemma-3} fails for one fixed $j$ is $\rho$, conditioning on $I_1, \dots, I_d$. Since all elements in $I_t$ are distinct for each $t$, the failure events for different $j$ are mutually independent. Therefore, the probability that fails for all $j$ is at most $\rho^{n^\varepsilon/2} < n^{-4}$. Combining with $\Pr[\text{cnt} < n^\varepsilon/2]$, the probability that (a) fails is at most $n^{-4} + n^{-4} < n^{-3}$. \qedhere
    \end{itemize}
\end{proof}
\subsection{The Algorithm}\label{sec:4.4}

In this subsection, we give an algorithm along with its correctness. For the number of colors used, refer to \autoref{sec:4.5}.

\subsubsection{Phase One}

In Phase 1, for each arrival of vertex $v \in T$, we find a vertex adjacent to $v$ whose value in $\overline{A}_1$ is $1$; let such a vertex be $s$. Then, we set Phase-1 parent of $v$ as $p_1(v) = s$. If no such $s$ exists, our algorithm returns \textsc{Fail}. At the end of Phase 1, $v$ remains uncolored and proceeds to Phase 2.

\begin{lemma}\label{lem:4-phase-one-fail}
    For each $v \in T$, our algorithm returns \textsc{Fail} in Phase 1 with a probability of less than $n^{-3}$.
\end{lemma}

\begin{proof}
    By $|N_S(v)| \geq n^{11/23+\varepsilon}$ and $\Pr[\overline{A}_1(s) = 1] = n^{-11/23}$ for each $s \in S$, the algorithm returns \textsc{Fail} with probability at most $(1 - n^{-11/23})^{n^{11/23+\varepsilon}} < n^{-3}$.
\end{proof}

\subsubsection{Phase Two}\label{sec:4.4.2}

In Phase 2, for each arrival of vertex $v \in T$, let $\widehat{N}(v) = \{v' \in N(v) : \tau_1(v') = \tau_1(v)\}$, which is the set of already arrived vertices whose tag is defined and the same as $\tau_1(v)$. First, we verify whether there exists an auxiliary sample $i$ $(1 \leq i \leq n^{11/23+2\varepsilon})$ where

\begin{equation}\label{eq:4-phase-two}
    \left\{
    \begin{aligned}
        &p_1(v) \in A_2^i, \\
        &p_1(v') \notin A_2^i
        \quad \text{for all } v' \in \widehat{N}(v).
    \end{aligned}
    \right.
\end{equation}

\begin{figure}[t]
    \centering
    \includegraphics[width=\linewidth]{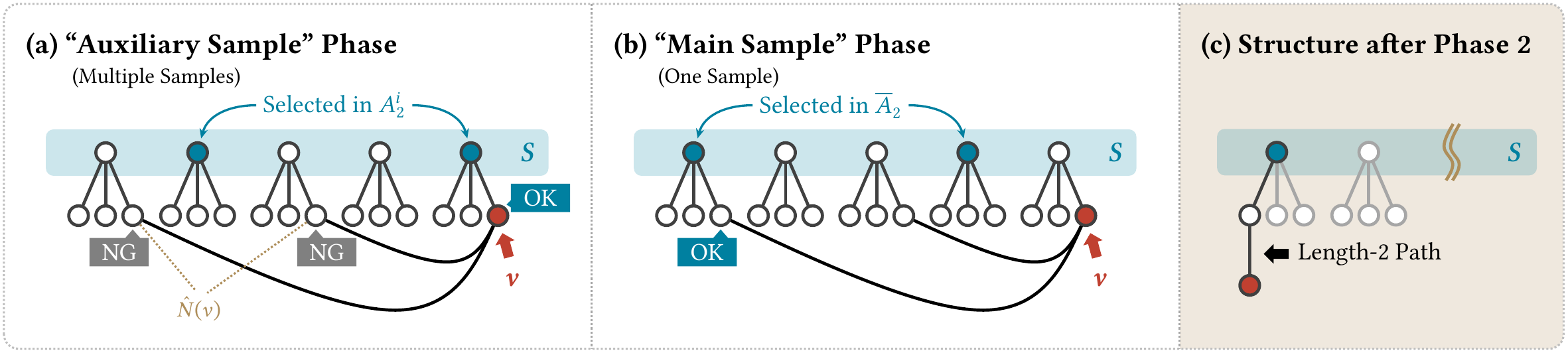}
    \caption{(a) The structure when hitting an auxiliary sample $i$. (b) The structure when hitting the main sample. (c) The structure when $v$ proceeds to Phase 3.}
    \label{fig:4-phase-two}
\end{figure}

\noindent
This means that in the $i$-th sample of $A_2$, the parent of $v$ is selected, but all neighbor vertices (whose tag is the same) are not selected (see \autoref{fig:4-phase-two} (a)). In this case, we color $v$ with color $(2, \tau_1(v), i)$; this is valid due to \autoref{lem:4-phase-two-correctness}.

Otherwise, in the main sample $\overline{A}_2$, with high probability there must be a neighbor $v' \in \widehat{N}(v)$ where $p_1(v') \in \overline{A}_2$ (\autoref{fig:4-phase-two} (b)). This is due to \autoref{lem:4-phase-two-fail}; intuitively, the reason is that the degree $|\widehat{N}(v)|$ is likely to be large when no valid sample $i$ is found. If such a neighbor $v'$ exists, set the Phase-2 parent as $p_2(v) = v'$ and proceed to Phase 3; at this point, a length-2 path shown in \autoref{fig:4-phase-two} (c) appears. Otherwise, return \textsc{Fail}.

\begin{lemma}\label{lem:4-phase-two-correctness}
    For each $(c, i)$, no two vertices whose color is $(2, c, i)$ are adjacent.
\end{lemma}

\begin{proof}
    For contradiction, let $v_a, v_b$ be two adjacent vertices whose color is $(2, c, i)$, and $v_b$ arrives later than $v_a$. In this case, since $\tau_1(v_a) = \tau_1(v_b) = c$, it must be $v_a \in \widehat{N}(v_b)$. Due to $p_1(v_a) \in A_2^{i}$, the second condition in \autoref{eq:4-phase-two} fails when receiving $v_b$, and thus $v_b$ must not be colored $(2, c, i)$. Therefore, \autoref{lem:4-phase-two-correctness} holds.
\end{proof}

\begin{lemma}[Why tag is required]\label{lem:4-tag-differ}
    For any $v' \in \widehat{N}(v)$, $p_1(v) \neq p_1(v')$ holds.
\end{lemma}

\begin{proof}
    By the definition of $\widehat{N}(v)$, $\tau_1(v) = \tau_1(v')$. Therefore, if $p_1(v) = p_1(v')$, it means that \textsc{Bipartite} colors the adjacent vertices with the same color. Therefore, \autoref{lem:4-tag-differ} holds.
\end{proof}

\begin{lemma}\label{lem:4-phase-two-fail}
    For each $v \in T$, our algorithm returns \textsc{Fail} in Phase 2 with probability of $n^{-3}$ or less.
\end{lemma}

\begin{proof}
    We can show \autoref{lem:4-phase-two-fail} by applying \autoref{lem:4-two-hit-lemma} (Two-Hit Lemma) with $d = 1$ as follows:
    \begin{equation*}
        \left\{
        \begin{aligned}
            &U_1 = S, \ \overline{E}_1 = \overline{A}_2, \ E_1^i = A_2^i \ (i \in \{1, \dots, n^{11/23+2\varepsilon}\}), \ \alpha_1 = 11/23 \\
            &x = (p_1(v)), \text{ and } K = \{(p_1(v')) : v' \in \widehat{N}(v)\}
        \end{aligned}
        \right.
    \end{equation*}
    \noindent
    Note that we can apply the Two-Hit Lemma due to $x_1 \neq k_1$ for all $k = (k_1) \in K$ because of \autoref{lem:4-tag-differ}.
\end{proof}

\subsubsection{Phase Three}

\begin{figure}[t]
    \centering
    \includegraphics[width=\linewidth]{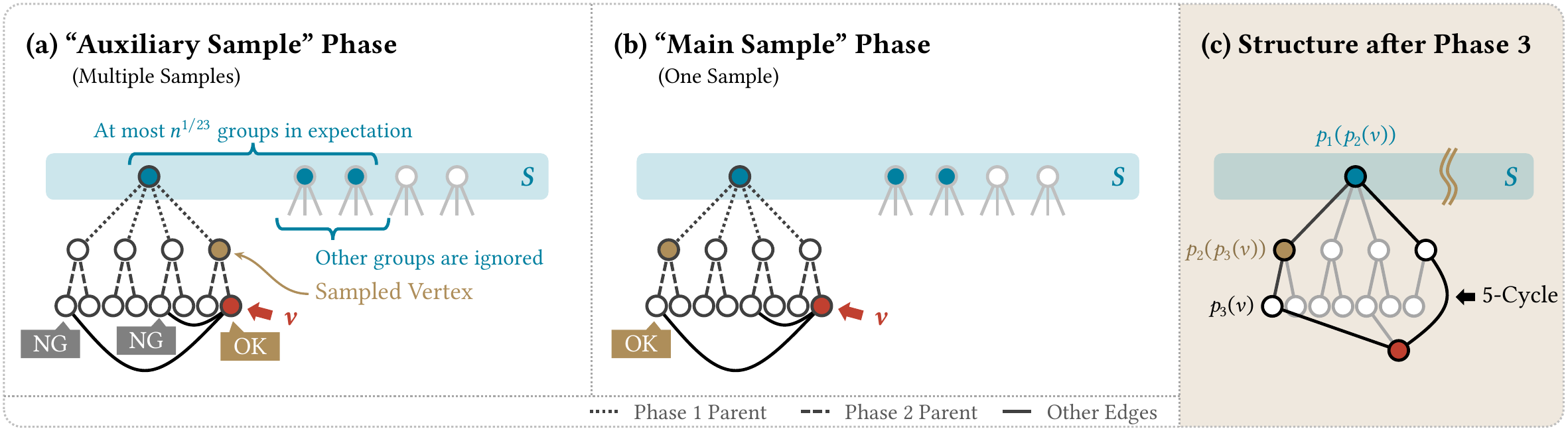}
    \caption{(a) The structure when hitting an auxiliary sample $i$. Dotted lines, dashed lines, and solid lines represent the Phase-1 parents, Phase-2 parents, and other edges. (b) The structure when hitting the main sample. (c) The structure when $v$ proceeds to Phase 4.}
    \label{fig:4-phase-three}
\end{figure}

Phase 3 is similar to Phase 2, but we use a disjoint set of colors for different $p_1(p_2(v))$. We call the set of vertices with the same $p_1(p_2(v))$ a \emph{group}. Importantly, there are only $n^{1/23}$ groups in expectation, because $p_1(p_2(v))$ belongs in both $\overline{A}_1$ and $\overline{A}_2$. Let
\begin{equation*}
    \widehat{N}(v) = \{v' \in N(v) : \tau_2(v') = \tau_2(v) \text{ and } p_1(p_2(v')) = p_1(p_2(v))\}.
\end{equation*}
\noindent
The first step is to find the auxiliary sample $i$ that meets the following conditions (see \autoref{fig:4-phase-three} (a)):
\begin{equation}\label{eq:4-phase-three}
    \left\{
    \begin{aligned}
        &p_2(v) \in B_3^i, \\
        &p_2(v') \notin B_3^i
        \quad \text{for all } v' \in \widehat{N}(v).
    \end{aligned}
    \right.
\end{equation}
\noindent
If such an $i$ exists, we color $v$ with color $(3, \tau_2(v), i, p_1(p_2(v)))$. Otherwise, in the main sample $\overline{B}_3$, with high probability there is a neighbor $v' \in \widehat{N}(v)$ where $p_2(v') \in \overline{B}_3$ (\autoref{fig:4-phase-three} (b)). If $v'$ exists, we set the Phase-3 parent as $p_3(v) = v'$ and proceed to Phase 4. Otherwise, return \textsc{Fail}. At the end of Phase 3, a structure in \autoref{fig:4-phase-three} (c) is constructed. Importantly, the top vertex $p_1(p_2(v))$ corresponds to vertex $a$ in \autoref{fig:4-sketch}.

\begin{lemma}\label{lem:4-phase-three-correctness}
    For each $(c, i, \mathrm{idx})$, no two vertices whose color is $(3, c, i, \mathrm{idx})$ are adjacent.
\end{lemma}

\begin{proof}
    This can be shown analogously as \autoref{lem:4-phase-two-correctness}.
\end{proof}

\begin{lemma}\label{lem:4-phase-three-fail}
    For each $v \in T$, our algorithm returns \textsc{Fail} in Phase 3 with probability of $n^{-3}$ or less.
\end{lemma}

\begin{proof}
    We can show \autoref{lem:4-phase-three-fail} by applying \autoref{lem:4-two-hit-lemma} (Two-Hit Lemma) with $d = 1$ as follows:
    \begin{equation*}
        \left\{
        \begin{aligned}
            &U_1 = T, \ \overline{E}_1 = \overline{B}_3, \ E_1^i = B_3^i \ (i \in \{1, \dots, n^{10/23+2\varepsilon}\}), \ \alpha_1 = 10/23 \\
            &x = (p_2(v)), \text{ and } K = \{(p_2(v')) : v' \in \widehat{N}(v)\}
        \end{aligned}
        \right.
    \end{equation*}
    \noindent
    Note that we can apply the Two-Hit Lemma due to $x_1 \neq k_1$ for all $k = (k_1) \in K$ because of \autoref{lem:4-tag-differ}.
\end{proof}

\subsubsection{Phase Four}

\begin{figure}[t]
    \centering
    \includegraphics[width=\linewidth]{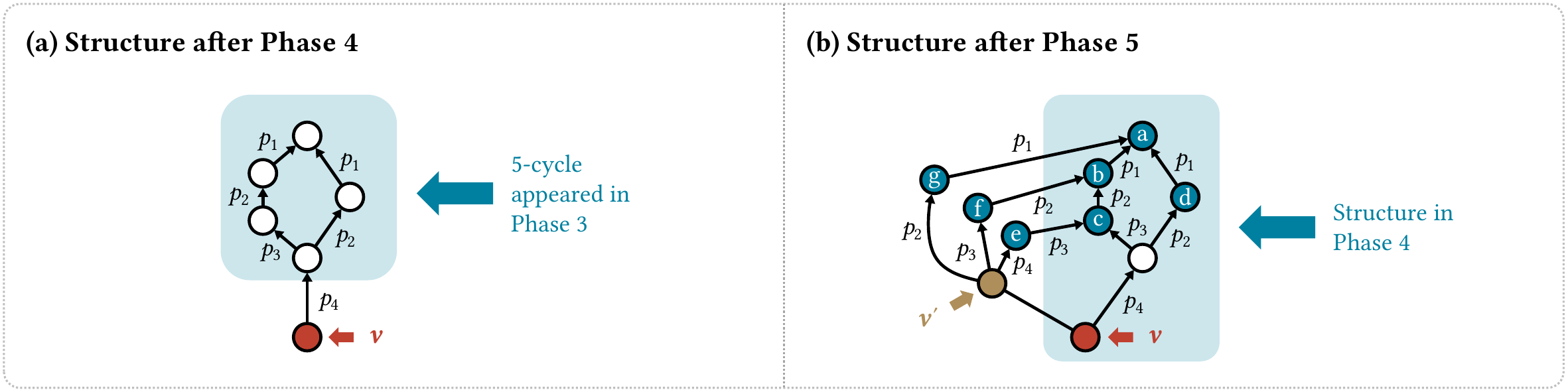}
    \caption{(a) The structure appears at Phase 4. (b) The structure appears at Phase 5.}
    \label{fig:4-phase-four-five}
\end{figure}

In Phase 4, similar to Phase 3, we call the set of vertices with the same $p_2(p_3(v))$ a \emph{group}, and use disjoint colors for different groups. Importantly, there are only $n^{2/23}$ groups in expectation, which will be shown in \autoref{sec:4.5}. Let
\begin{equation*}
    \widehat{N}(v) = \{v' \in N(v) : \tau_2(v') = \tau_2(v) \text{ and } \tau_3(v') = \tau_3(v) \text{ and } p_2(p_3(v')) = p_2(p_3(v))\};
\end{equation*}
\noindent
note that in Phase 4, both tags must match to belong to $\widehat{N}(v)$. The first step is to find an auxiliary sample pair $(i, j)$ that meets the following conditions. Note that we define $\mathrm{hit}^{i,j}(v) = \text{true}$ if and only if $p_2(v) \in B_4^i$ and $p_3(v) \in C_4^j$.
\begin{equation}\label{eq:4-phase-four}
    \left\{
    \begin{aligned}
        &\mathrm{hit}^{i,j}(v) = \text{true}\\
        &\mathrm{hit}^{i,j}(v') = \text{false}
        \quad \text{for all } v' \in \widehat{N}(v).
    \end{aligned}
    \right.
\end{equation}
\noindent
If such $(i, j)$ exists, we color $v$ with color $(4, \tau_2(v), \tau_3(v), i, j, p_2(p_3(v)))$. Otherwise, define $\mathrm{hit}(v) = \text{true}$ if $p_2(v) \in \overline{B}_4$ and $p_3(v) \in \overline{C}_4$. Then, with high probability there is a neighbor $v' \in \widehat{N}(v)$ where $\mathrm{hit}(v') = \text{true}$. If such $v'$ exists, we set the Phase-4 parent as $p_4(v) = v'$ and proceed to Phase 5. Otherwise, return \textsc{Fail}. At the end of Phase 4, the structure in \autoref{fig:4-phase-four-five} (a) is constructed.

\begin{lemma}\label{lem:4-phase-four-correctness}
    For each $(c_1, c_2, i, j, \mathrm{idx})$, no two vertices whose color is $(4, c_1, c_2, i, j, \mathrm{idx})$ are adjacent.
\end{lemma}

\begin{proof}
    This can be shown analogously as \autoref{lem:4-phase-two-correctness}.
\end{proof}

\begin{lemma}\label{lem:4-phase-four-fail}
    For each $v \in T$, our algorithm returns \textsc{Fail} in Phase 4 with probability of $n^{-3}$ or less.
\end{lemma}

\begin{proof}
    We can show \autoref{lem:4-phase-four-fail} by applying \autoref{lem:4-two-hit-lemma} (Two-Hit Lemma) with $d = 2$ as follows:
    \begin{equation*}
        \left\{
        \begin{aligned}
            &U_1 = T, \ \overline{E}_1 = \overline{B}_4, \ E_1^i = B_4^i \ (i \in \{1, \dots, n^{1/23+2\varepsilon}\}), \ \alpha_1 = 1/23 \\
            &U_2 = T, \ \overline{E}_2 = \overline{C}_4, \ E_2^j = C_4^j \ (j \in \{1, \dots, n^{8/23+2\varepsilon}\}), \ \alpha_2 = 8/23 \\
            &x = (p_2(v), p_3(v)), \text{ and } K = \{(p_2(v'), p_3(v')) : v' \in \widehat{N}(v)\}
        \end{aligned}
        \right.
    \end{equation*}
    \noindent
    We can apply Two-Hit Lemma by $x_1 \neq k_1$ and $x_2 \neq k_2$ for all $k = (k_1, k_2) \in K$ due to \autoref{lem:4-tag-differ}.
\end{proof}

\subsubsection{Phase Five}\label{sec:4.4.5}

Finally, we explain the last phase out of five. First, we define a group as the set of vertices with the same $p_3(p_4(v))$ (as shown in \autoref{sec:4.5}, there are at most $n^{5/23}$ groups in expectation). Let
\begin{equation*}
    \widehat{N}(v) = \{v' \in N(v) : (\tau_2(v'), \tau_3(v'), \tau_4(v')) = (\tau_2(v), \tau_3(v), \tau_4(v)) \text{ and } p_3(p_4(v')) = p_3(p_4(v))\}.
\end{equation*}
\noindent
Then, as we did in Phase 4, we look at auxiliary and main samples. For auxiliary samples, we define
\begin{equation}\label{eq:4-phase-five}
    \mathrm{hit}^{i,j,k}(v) = \text{true} \ \iff \ p_2(v) \in B_5^i, \ p_3(v) \in C_5^j, \ \text{and} \ p_4(v) \in D_5^k
\end{equation}
\noindent
and if the three-dimensional version of \autoref{eq:4-phase-four} holds for a tuple $(i, j, k)$, we color $v$ with color $(5, \tau_2(v), \tau_3(v), \tau_4(v), i, j, k, p_3(p_4(v)))$. Otherwise, we proceed to main sample. We define $\mathrm{hit}(v)$ similar to \autoref{eq:4-phase-five}, and if there is no $v' \in \widehat{N}(v)$ such that $\mathrm{hit}(v') = \text{true}$, return \textsc{Fail}. At this point, the following two lemmas hold, which can be proved similarly to \autoref{lem:4-phase-four-correctness} and \autoref{lem:4-phase-four-fail}.

\begin{lemma}\label{lem:4-phase-five-correctness}
    For each $(c_1, c_2, c_3, i, j, k, \mathrm{idx})$, no two vertices whose color is $(5, c_1, c_2, c_3, i, j, k, \mathrm{idx})$ are adjacent.
\end{lemma}

\begin{lemma}\label{lem:4-phase-five-fail}
    For each $v \in T$, our algorithm returns \textsc{Fail} in Phase 5 with probability of $n^{-3}$ or less.
\end{lemma}

\paragraph{Applying Banned Vertex Protocol.} Conversely, if such an $v'$ exists, it is time to apply \autoref{cor:4-ban-lemma} (Banned Vertex Protocol). At this point, the structure shown in \autoref{fig:4-phase-four-five} (b) appears (note that in this figure, there are edges $a$--$g$, $b$--$f$, and $c$--$e$ because of the group constraints; for example, in Phase 5, $p_3(p_4(v)) = p_3(p_4(v'))$ holds). Let
\begin{equation*}
    \left\{
    \begin{aligned}
        &a = p_1(p_2(v)) \ (= p_1(p_2(p_4(v)))) \\
        &b = p_2(p_3(v)) \ (= p_2(p_3(p_4(v)))) \\
        &c = p_3(p_4(v)), d = p_2(p_4(v)), e = p_4(v'), f = p_3(v'), g = p_2(v').
    \end{aligned}
    \right.
\end{equation*}
\noindent
Then, if we know the color of $\{a, b, c, d, e, f, g\}$ in a 3-coloring of $G$, then there are at most two possible colors for $v$ (we can prove it by enumerating all $3^{10}$ color assignments in \autoref{fig:4-phase-four-five} (b)). Utilizing this fact, we add each element of $\{a, b, c, d, e, f, g\}$ to the vertex set $X$ in \autoref{cor:4-ban-lemma}, if not added before. Then, add $v$ to the vertex set $Y$ in \autoref{cor:4-ban-lemma} and color it; this procedure concludes our five-phase algorithm.
\subsection{The Grand Finale}\label{sec:4.5}

Finally, we show that our algorithm uses $\widetilde{O}(n^{11/23+6\varepsilon})$ colors in the S-T problem. In our algorithm, if it does not return \textsc{Fail}, we use colors in (1) Phases 2--5 where the colors are represented as tuples, and (2) the Banned Vertex Protocol at the end of Phase 5. In the following, we analyze each of them.

\paragraph{Banned Vertex Protocol.} First, we analyze the number of colors used in the Banned Vertex Protocol. As written in \autoref{sec:4.4.5}, there are seven types of vertices $a, b, c, d, e, f, g$, and the implication of each type is shown in \autoref{tab:4-colors-2} (a).

To analyze the number of possible vertex choices for each type, let $H_i$ be the set of vertices that can be phase-$i$ parents over all vertices $v \in T$, that is, $H_i = \{p_i(v) : v \in T\}$ for each $i \in \{1, 2, 3, 4\}$. Then, each type of vertex is always included in \autoref{tab:4-colors-2} (b); for example, $a$ is always included in $H_1 \cap \overline{A}_2$. Below, we give two example proofs: $a, b, c, d$ can be shown analogous to \autoref{lem:4-finale-1} and $e, f, g$ can be shown analogous to \autoref{lem:4-finale-2}.

\begin{lemma}\label{lem:4-finale-1}
    If $x = p_3(p_4(v))$ (i.e., can be vertex $c$), then $x \in H_3 \cap \overline{C}_4$.
\end{lemma}

\begin{proof}
    First, due to $H_3 = \{p_3(v) : v \in T\}$, $x \in H_3$ holds. Second, at the end of Phase 4, the parent $p_4(v) = v'$ is decided so that (i) $p_2(v') \in \overline{B}_4$ and (ii) $p_3(v') \in \overline{C}_4$; due to (ii), $x \in \overline{C}_4$ holds. Therefore, \autoref{lem:4-finale-1} holds.
\end{proof}

\begin{lemma}\label{lem:4-finale-2}
    If $x = p_4(v')$ (i.e., can be vertex $e$), then $x \in H_4 \cap \overline{D}_5$.
\end{lemma}

\begin{proof}
    First, $H_4 = \{p_4(v) : v \in T\}$, $x \in H_4$ holds. In addition, at the end of Phase 5, the neighbor $v'$ is selected such that (i) $p_2(v') \in \overline{B}_5$, (ii) $p_3(v') \in \overline{C}_5$, and (iii) $p_4(v') \in \overline{D}_5$: due to (iii), $x \in \overline{D}_5$ holds. Therefore, \autoref{lem:4-finale-2} holds.
\end{proof}

Now, we analyze the number of possible choices. First, the following equation holds, where each equation above can be derived by the conditions when setting parents (e.g., in Phase 2, for the parent $p_2(v) = v'$, the Phase-1 parent of $v'$ must be in $\overline{A}_2$; see \autoref{sec:4.4.2}):
\begin{align*}
    H_1 & = \{ p_1(v) : v \in T \} \subseteq \overline{A}_1 \\
    H_2 & = \{ p_2(v) : v \in T \} \subseteq \{v \in T : p_1(v) \in \overline{A}_2 \}\\
    H_3 & = \{ p_3(v) : v \in T \} \subseteq \{v \in T : p_2(v) \in \overline{B}_3 \}\\
    H_4 & = \{ p_4(v) : v \in T \} \subseteq \{v \in T : p_2(v) \in \overline{B}_4 \text{ and } p_3(v) \in \overline{C}_4 \}.
\end{align*}
\noindent
Then, the following holds, where $w$ and $w'$ represents arbitrary vertex:
\begin{align*}
    \mathbb{E}[|H_1|] & \leq n \cdot \Pr[\overline{A}_1(w) = 1] = n^{12/23} \\
    \mathbb{E}[|H_2|] & \leq n \cdot \Pr[\overline{A}_2(w) = 1] = n^{12/23} \\
    \mathbb{E}[|H_3|] & \leq n \cdot \Pr[\overline{B}_3(w) = 1]  = n^{13/23} \\
    \mathbb{E}[|H_4|] & \leq n \cdot (\Pr[\overline{B}_4(w) = 1] \cdot \text{Pr}[\overline{C}_4(w') = 1]) = n^{14/23}.
\end{align*}
\noindent
To bound the number of possible choices for $a, \dots, g$, say, $S_a, \dots, S_g$, we can use the probability independence. For example, for vertex $c$ $(\in H_3 \cap \overline{C}_4)$, $H_3$ is determined solely by Phases 1--3, so $H_3$ and $\overline{C}_4$ are independent. Therefore, we obtain bounds shown in \autoref{tab:4-colors-2} (c)--(d). Since $\mathbb{E}[|X|] \leq \mathbb{E}[S_a + \cdots + S_g] = O(n^{11/23})$, by \autoref{cor:4-ban-lemma}, we use $\widetilde{O}(n^{11/23})$ colors in this protocol.

\begin{table}[t]
    \centering
%
\begingroup
\small
\renewcommand{\arraystretch}{1.14}
\setlength{\tabcolsep}{1.5pt}
\ifdefined\mathbb
  \def\VCE{\mathbb{E}}
\else
  \def\VCE{\mathrm{E}}
\fi
\begin{tabular*}{\linewidth}{@{\hspace{.4em}\extracolsep{\fill}}ccccc@{\hspace{.4em}}}
\hline
Vertex & (a) Definition & (b) Inclusion & (c) Calculation & (d) Bound for \#Choices \\
\hline
$a$ & $p_1(p_2(v))$ & $\in H_1\cap\overline{A}_2$
    & $\VCE|H_1|\,n^{-11/23}\le n^{12/23}/n^{11/23}$ & $n^{1/23}$ \\
$b$ & $p_2(p_3(v))$ & $\in H_2\cap\overline{B}_3$
    & $\VCE|H_2|\,n^{-10/23}\le n^{12/23}/n^{10/23}$ & $n^{2/23}$ \\
$c$ & $p_3(p_4(v))$ & $\in H_3\cap\overline{C}_4$
    & $\VCE|H_3|\,n^{-8/23}\le n^{13/23}/n^{8/23}$ & $n^{5/23}$ \\
$d$ & $p_2(p_4(v))$ & $\in H_2\cap\overline{B}_4$
    & $\VCE|H_2|\,n^{-1/23}\le n^{12/23}/n^{1/23}$ & $n^{11/23}$ \\
$e$ & $p_4(v')$ & $\in H_4\cap\overline{D}_5$
    & $\VCE|H_4|\,n^{-3/23}\le n^{14/23}/n^{3/23}$ & $n^{11/23}$ \\
$f$ & $p_3(v')$ & $\in H_3\cap\overline{C}_5$
    & $\VCE|H_3|\,n^{-2/23}\le n^{13/23}/n^{2/23}$ & $n^{11/23}$ \\
$g$ & $p_2(v')$ & $\in H_2\cap\overline{B}_5$
    & $\VCE|H_2|\,n^{-1/23}\le n^{12/23}/n^{1/23}$ & $n^{11/23}$ \\
\hline
\end{tabular*}%
\endgroup
    \caption{The number of choices for vertices $a$--$g$ in Banned Vertex Protocol.}
    \label{tab:4-colors-2}
\end{table}

\paragraph{Phases 2--5.} Next, we analyze the number of colors used in Phases 2--5, other than the Banned Vertex Protocol. First, the numbers of groups created in Phases 3, 4, and 5 are at most $n^{1/23}$, $n^{2/23}$, and $n^{5/23}$ in expectation, respectively. This is because the group for each phase are $p_1(p_2(v)), p_2(p_3(v)),$ and $p_3(p_4(v))$, and it is exactly the same as vertex $a, b,$ and $c$ in \autoref{tab:4-colors-2}. Since the number of colors used for each phase can be described as
\begin{equation*}
    \text{(Groups)} \times \text{(Product of auxiliary samples)} \times (\log n)^{\text{Tags}},
\end{equation*}
\noindent
the results becomes \autoref{tab:4-colors-1}. In total, we use $\widetilde{O}(n^{11/23+2\varepsilon}) + \widetilde{O}(n^{11/23+2\varepsilon}) + \widetilde{O}(n^{11/23+4\varepsilon}) + \widetilde{O}(n^{11/23+6\varepsilon}) = \widetilde{O}(n^{11/23+6\varepsilon})$ colors in Phases 2--5.

\begin{table}[t]
    \centering
%

\begingroup
\small
\setlength{\tabcolsep}{1.5pt}
\begin{tabular*}{\linewidth}{@{\hspace{.5em}\extracolsep{\fill}}rrrrr@{\hspace{.5em}}}
\hline
Phase & Groups & Auxiliary Sample Sizes & Tags & \#Colors \\
\hline
1 & --- & --- & --- & --- \\
2 & $1$ & $n^{11/23+2\epsilon}\;(A_2^i)$
  & $1$ & $n^{11/23+2\epsilon}\log n$ \\
3 & $n^{1/23}$ & $n^{10/23+2\epsilon}\;(B_3^i)$
  & $1$ & $n^{11/23+2\epsilon}\log n$ \\
4 & $n^{2/23}$ & $n^{1/23+2\epsilon}\;(B_4^i),\,n^{8/23+2\epsilon}\;(C_4^i)$
  & $2$ & $n^{11/23+4\epsilon}\log^{2} n$ \\
5 & $n^{5/23}$ & $n^{1/23+2\epsilon}\;(B_5^i),\,n^{2/23+2\epsilon}\;(C_5^i),\,n^{3/23+2\epsilon}\;(D_5^i)$
  & $3$ & $n^{11/23+6\epsilon}\log^{3} n$ \\
\hline
\end{tabular*}%
\endgroup
    \caption{Upper bounds on the expected number of
    colors used in each phase. The number of colors used can be calculated as (Groups) $\times$ (Product of auxiliary samples) $\times$ $(\log n)^{\text{Tags}}$.}
    \label{tab:4-colors-1}
\end{table}

\vspace{1.0em}

Finally, we show the main theorem.

\begingroup
\def\thetheorem{\ref{thm:1-main-2}}
\begin{theorem}
    For every fixed $\varepsilon' > 0$, there exists a randomized online coloring algorithm for 3-colorable graphs that uses $O(n^{11/23+\varepsilon'})$ colors in expectation.
\end{theorem}
\addtocounter{theorem}{-1}
\endgroup

\begin{proof}
    First, the algorithm never assigns the same colors to adjacent vertices by \autoref{cor:4-ban-lemma}, \autoref{lem:4-phase-two-correctness}, \autoref{lem:4-phase-three-correctness}, \autoref{lem:4-phase-four-correctness}, and \autoref{lem:4-phase-five-correctness}. Second, the algorithm returns \textsc{Fail} with probability less than $5n^{-2}$ by \autoref{lem:4-phase-one-fail}, \autoref{lem:4-phase-two-fail}, \autoref{lem:4-phase-three-fail}, \autoref{lem:4-phase-four-fail}, \autoref{lem:4-phase-five-fail}, and $n(n^{-3} + n^{-3} + n^{-3} + n^{-3} + n^{-3}) = 5n^{-2}$. It implies that the expected number of colors used for the fallback procedure for \textsc{Fail} (see \autoref{sec:4.3}) is at most $5n^{-1}$, which is negligible. Third, the expected number of colors used when our algorithm does not return \textsc{Fail} is $\widetilde{O}(n^{11/23+6\varepsilon})$, due to the analysis shown in \autoref{tab:4-colors-2} (b) and \autoref{tab:4-colors-1}, including \autoref{lem:4-finale-1} and \autoref{lem:4-finale-2}. Finally, by \autoref{lem:s-t-problem} and setting $\varepsilon = \varepsilon'/7$, we reach the conclusion of \autoref{thm:1-main-2}.
\end{proof}

\section{Conclusion}\label{sec:5}

In this paper, we studied the online coloring of 3-colorable graphs. The best previous bounds were $\widetilde{O}(n^{2/3})$ for deterministic algorithms and $\widetilde{O}(n^{1/2})$ for randomized algorithms (in expectation). We improved both of them; we achieved  $O(n^{1/2+\varepsilon})$ colors for the deterministic case and $O(n^{11/23+\varepsilon})$ colors for the randomized case.

In particular, for the deterministic case (\autoref{sec:3}), we used an algorithm for graphs without short odd cycles \cite{YY26}. Here, Yoneda and Yoneda \cite{YY26} studied the question of online coloring for graphs without short odd cycles, with the hope that it may lead to an improvement on the 3-colorable case. Our results have brought this objective to fruition.

However, the biggest limitation of our paper is the fact that neither of our algorithms runs in polynomial time. For example, for the randomized case (\autoref{sec:4}), we used the Banned Vertex Protocol, which runs in exponential time. Therefore, our results are not strictly superior to previous results \cite{Kie98b, KYY27}. Instead, our results are complementary; if some seek polynomial-time algorithms, the previous methods are better. Finally, we conclude this paper with the following conjectures:

\begin{conjecture}\label{con:5-1}
    For some constant $\varepsilon > 0$, there exists a polynomial-time deterministic online coloring algorithm that colors any 3-colorable graph with $O(n^{2/3-\varepsilon})$ colors.
\end{conjecture}

\begin{conjecture}\label{con:5-2}
    For some constant $\varepsilon > 0$, there exists a polynomial-time randomized online coloring algorithm that colors any 3-colorable graph with $O(n^{1/2-\varepsilon})$ colors in expectation.
\end{conjecture}

\begin{conjecture}\label{con:5-3}
    For some constant $\varepsilon > 0$, there exists a deterministic online coloring algorithm that colors any 3-colorable graph with $O(n^{1/2-\varepsilon})$ colors, if we allow super-polynomial runtime.
\end{conjecture}
\section*{Relation to a Recent Preprint}

We are aware of an independent and concurrent work by Li and Li \cite{LL26} that claims to achieve $O(n^{1/2+\varepsilon})$ colors for the deterministic case, which yields the same result as \autoref{thm:1-main-1}. We independently obtained \autoref{thm:1-main-1} on November 22nd, 2026, which is earlier than publication date of \cite{LL26} (November 29th, 2026).

We believe our paper is easier to understand than this preprint. Indeed, the preprint explicitly state that \emph{``the authors will try to improve the exposition in a possible future version''} in the Declaration of AI Usage section. As of December 29th, 2026, the available manuscript remains Version 1. We also made an effort to understand the preprint, but it was hard to follow, and therefore we are still not able to verify the result with their manuscript alone.

Note that we obtained \autoref{thm:1-main-2} (the randomized $O(n^{11/23+\varepsilon})$ result) on December 15th, 2026; we obtain a weaker result that claims $\widetilde{O}(n^{35/71})$ as early as November 22nd, 2026. Upon request, we can disclose these write-ups dated November 22nd, 2026, and December 15th, 2026.

\section*{AI Usage Disclosure}

The authors extensively used OpenAI's large language models, GPT-6 Astra, GPT-6.2 Astra, and GPT-6.3 Astra, during the proof exploration phase, in collaboration with the authors. For \autoref{thm:1-main-1} (deterministic), the human authors gave a hint that implies ``considering odd girth, including the idea in \cite{YY26}, may help improve the results’’; this is one of the core ideas in \autoref{sec:3}. Then, on November 22nd, 2026, GPT-6.2 Astra Ultra came up with the solution with 23 minutes of thinking time. For \autoref{thm:1-main-2} (randomized), human authors gave a hint that implies considering distance-2 or further neighbors is necessary to crack the $\widetilde{O}(n^{1/2})$-barrier; this is the core idea explained in \autoref{sec:4.1}. Then, on November 22nd, 2026, GPT-6.2 Astra Ultra came up with an $\widetilde{O}(n^{35/71})$-color solution with 64 minutes of thinking time, which was further improved to $\widetilde{O}(n^{11/23+\varepsilon})$ colors on December 15th, 2026. In summary, human authors provided some parts of the overall direction, and the AIs filled in the remaining parts, including completing the proof.

For writing, we used GPT-6.2 Astra and GPT-6.3 Astra for correctness checks and presentation polishes, but the initial draft was entirely written by human authors. Specifically, after understanding the original AI-generated proof, the authors wrote the manuscript without accessing the AI-generated manuscripts that were obtained on November 22nd, 2026, and December 15th, 2026. In addition, during the writing phase, we made the solution substantially more intuitive compared to the original AI-generated proof. Finally, the authors take full responsibility for the correctness, contents, and readability of the paper.

\printbibliography

\end{document}